%% file: Biometrika2025/paper_arxiv.tex
\documentclass[11pt, a4paper]{article}

\usepackage[T1]{fontenc}
\usepackage{listings}
\usepackage{url}
\usepackage[margin=1in]{geometry} 
\usepackage{algorithm}
\usepackage{algorithmic}
\usepackage{subfigure}

\usepackage{natbib}
\usepackage[colorlinks=true,citecolor=red,linkcolor=blue,urlcolor=blue]{hyperref}

\usepackage{booktabs, makecell, array, xcolor,tabularx}
\usepackage{amsmath}                              
\usepackage{graphicx}         
\usepackage{booktabs}         
\newcommand{\appendixone}{}

\newcommand{\appendixthree}{}
\newcommand{\appendixfour}{}
\newcommand{\of}{Proof of }

\usepackage{algorithm}
\usepackage{algorithmic}
\usepackage{xparse}

\NewDocumentEnvironment{algo}{o}
{%
  \begin{algorithm}[H]
  \IfValueT{#1}{\caption{#1}}%
}
{%
  \end{algorithm}
}

\usepackage{paper}
\usepackage{amsmath,amssymb}
\usepackage{color}
\usepackage{authblk}
\usepackage{changes}
\usepackage{cancel}
\usepackage{caption}
\usepackage{pgfplots}
\usepackage{pgfplotstable}
\pgfplotsset{compat=1.18}
\title{Robust estimation of max-location models}

\author{Yun Ma and 
Pengkun Yang\thanks{Y.\ Ma and P.\ Yang are with Department of Statistics and Data Science, Tsinghua University. 
P.\ Yang is supported in part by the National Key R\&D Program of China 2024YFA1015800, the NSFC Grant 12101353, and Tsinghua University Dushi Program.
}
}

\begin{document}
\maketitle

\input{Biometrika2025/abstract}

\tableofcontents
\input{Biometrika2025/main_page}

\bibliography{Biometrika2025/paper-ref}
\bibliographystyle{alpha}
\appendix
\newpage
\input{Biometrika2025/appendix}

\end{document}

%% file: Biometrika2025/abstract.tex
\begin{abstract}
Extremal dependence occurs frequently in modelling heterogeneous data. Motivated by the max-linear structure and its recent statistical applications, we focus on the location model version where the output is determined by a max-type competition among latent components perturbed by noise. Inspired by generalized method of moments estimation, we propose a robust and flexible estimation approach called the generalized method of $L$-estimation and establish its asymptotic guarantees. Numerical experiments illustrate the finite-sample performance and robustness of the proposed methods. 
Non-asymptotic results further reveal a U-shaped dependence of the estimation error on the noise level.


\end{abstract}

%% file: Biometrika2025/main_page.tex
\section{Introduction}
\label{sec:intro}
Data heterogeneity is a central topic in modern statistics, where observations are often generated from multiple subpopulations and latent mechanisms. A vast literature has been devoted to modelling heterogeneous data. Within a linear framework,  mixture models provide a widely used approach with simplicity and interpretability (see, e.g., \citep{L95}), where the population distribution is expressed as a weighted sum of component distributions from a common family.

However, in many practical scenarios, subpopulations exhibit complex interactions beyond linear dependence. One common form of nonlinearity is extremal dependence, where observations are driven by the most influential or extreme component, possibly with additional noise, rather than by an average or aggregated effect. 
The extreme structure widely appears across domains in economics \citep{embrechts2013modelling}, environmental science \citep{Davison12spatial}, among others.


Motivated by max-stable theory on the limiting laws of maxima of random variables \citep{haan1984stable}, there has been growing statistical interest in max-linear structures as tractable representations of extremal dependence. The max-linear structure incorporates linear dependence within each component with a max-type aggregation across components, and has found a range of extensions in factor models \citep{Cui2018factor}, regression models \citep{Cui21Maxlinear}, and graphical models \citep{Nadine2017graph}.

In this paper, we focus on the competing nature of the max-linear structure by considering its location-model version, called the \textit{max-location} model. The max-location model consists of components indexed by location parameters, each perturbed by independent additive noise, and the observation is the component with the largest value. In particular, we adopt a general non-parametric formulation on the noise distribution, which includes the Gaussian case and heavier-tailed distributions. The non-parametric formulation naturally motivates the use of linear estimators of order statistics ($L$-estimators) for robust and accurate estimation.
For the specific purpose of location parameter estimation, we propose the framework of \textit{Generalized Method of $L$-estimation (GML)} that jointly optimizes the weighted $L$-estimation error on multiple linearly independent functionals over the parameter space. The GML framework is closely related to the Generalized Method of Moments \citep{hansen1982gmm}, but differs in that it relies on estimating equations based on $L$-functionals rather than moment conditions. 
This formulation combines the robustness of \(L\)-estimators with the flexibility of using multiple ingredient functions.
We develop asymptotic results on consistency and asymptotic normality, and provide numerical evidence on the performance of GML.
Moreover, we identify a phenomenon in which a non-zero noise level is essential for estimation, in contrast to the usual view that smaller noise improves performance. Non-asymptotic minimax bounds are developed to rigorously characterize this U-shaped dependence on the noise level.
The GML framework can also be extended to max-linear regression by replacing the location parameters with linear predictors and estimating the regression coefficients through generalized estimating equations obtained by differentiating the corresponding GML objective.


\section{Model and method}
\label{sec:model}
\subsection{Max-location model}
The main focus of the paper is the  following \textit{max-location} model
\begin{align}
\label{eq:model}
    X_i = \max \{ \theta_1 + \epsilon_{i,1}, \ldots, \theta_k + \epsilon_{i,k} \},
\end{align}
where $\theta = (\theta_1,\ldots,\theta_k) \in \Theta \subset \reals^k$ is the vector of location parameters,  and the errors satisfy $\epsilon_{i,1},\ldots,\epsilon_{i,k}\iiddistr F$.
Throughout the paper, we assume that $F$ is continuous, and without loss of generality that $\theta\in \reals^k_{{\uparrow}} \triangleq \{\theta\in\reals^k \mid  \theta_1\leq \ldots \leq \theta_k\}$. 
The number of components \(k\) is generally identifiable from the model (see Proposition~\ref{prop:identify}), which is also  assumed to be known.

This model shares the same competing structure as max-linear models. For example, the max-linear regression model \citep{Cui21Maxlinear} assumes the linear model \(\theta_i = \beta_i^\top x\) with Gaussian noise.
Let $F_\theta(x) = \prod_{j=1}^k F(x - \theta_j)$ be the cumulative distribution function (c.d.f.) of $X_1$.
Compared to the location mixture model $X_i \sim \sum_{j=1}^k w_j F(\cdot - \theta_j)$ that also involves $k$ shifted components, the max-location model is inherently non-linear across components due to extremal dependence.
For a fixed noise law \(F\), the following conditions guarantee parameter identifiability, which is essential for consistent estimation.
\begin{proposition}[Parameter identifiability]
\label{prop:identify}
Suppose that \(F(x)>0\) for all \(x\in\mathbb R\), and there exists \(m\in \naturals\) such that the $m$th weak derivative $\ell^{(m)}$ of $\ell=\log F$
belongs to \(L^1(\mathbb R)\) and $\ell^{(m)}\not\equiv 0$ a.e. Then, for any $k,k'\in\naturals$, \(\theta \in\mathbb R^k_{\uparrow}\), and \(\theta'\in\mathbb R^{k'}_{\uparrow}\), $F_\theta=F_{\theta'}$ if and only if $k=k'$ and $\theta=\theta'$.
\end{proposition}

The condition of Proposition~\ref{prop:identify} encompasses various noise distributions  including Gaussian, Laplace, Student's $t$, etc. A typical non-identifiable case is the standard Gumbel noise $F(x)=\exp(-e^{-x})$, where
$F_\theta(x)=\exp(-e^{-x}\sum_{j=1}^k e^{\theta_j})$ depends on \(\theta\) only through
\(\sum_{j=1}^k e^{\theta_j}\).

Another distinctive feature of this model is the U-shaped dependence of the estimation error on the noise level. 
By noting that  $X_i = \max_{j\in[k]} \theta_j$ if $\epsilon_{i,j} = 0$, a positive noise level is necessary for identification and estimation as it allows components with smaller locations to occasionally dominate. Also, estimation accuracy naturally deteriorates as the noise variance diverges. This U-shaped dependence is illustrated in the following example from an asymptotic viewpoint, and more precise non-asymptotic results are further developed in Section~\ref{sec:non-asymp}.
\begin{example}[Gaussian noise]
    Set $k=2$ and $\Theta = (\theta_1,0)$ with $\theta_1<0$.
    Let $F = \Phi_\sigma$ be the c.d.f.\ of $N(0,\sigma^2)$ with density $\phi_\sigma$, and denote $\Phi=\Phi_1, \phi=\phi_1$.
    The Fisher information for $\theta_1$ is 
    \begin{align*}
        I(\theta_1)  = \Expect \pth{ \frac{\partial \log f_\theta}{\partial \theta_1} }^2 
         = \frac{1}{\sigma^2}\int \frac{ \pth{\phi'\pth{y-\theta_1/\sigma}\Phi(y) + \phi\pth{y-\theta_1/\sigma}\phi(y)}^2}{ \phi\pth{y-\theta_1/\sigma}\Phi(y) + \Phi\pth{y-\theta_1/\sigma}\phi(y)} \diff y. 
    \end{align*}
Direct calculation shows that $I(\theta_1) \to 0$ as either $\sigma \to \infty$ or $\sigma \to 0$. Therefore, the Fisher information degenerates as the noise level diverges or vanishes.

\end{example}

\subsection{Robust estimation via L-statistics}

The noise distribution may depart from Gaussianity due to heavy-tailed data or transformations of variables. To accommodate a general noise law, we
use the linear combinations of order statistics as a classical approach for robust estimation (see, \eg, \cite[Chap.~22]{van2000asymptotic}).
Given a sample $X=(X_1,\ldots,X_n) \iiddistr F_{\theta}$ with order statistics $X_{(1)} \leq \ldots \leq X_{(n)}$, let $F_n(x)=\sum_{i=1}^n \indc{X_i\leq x}/n$ denote the empirical c.d.f.
Given coefficients $c_{n,i}\geq 0$,  $i\in[n]$ and a function  $g:\mathbb{R} \to \mathbb{R}$, the \textit{$L$-statistic} is defined as
\begin{align}
    \label{eq:hat_Tn}
    \hat T_n = \hat T_n(g) =  \frac{1}{n} \sum_{i=1}^n c_{n,i} g(X_{(i)}).
\end{align}
Letting $J_n(t) = 
c_{n,i}$ if $(i-1)/{n} < t \leq {i}/{n}$ and $J_n(0) = 
c_{n,1}$, we have $\hat T_n = \int g\circ F_n^{-1}(t) J_n(t) \diff t$, where $F_n^{-1}(t)=\inf\{x:F_n(x)\ge t\}$. 
Define the \textit{$L$-functional} with
\textit{score function} $J$ on $(0,1]$ as
\begin{align}
\label{eq:L-func}
    T(F_\theta;g) 
    =  \int_0^1 g(F_\theta^{-1}(t)) J(t) \diff t.
\end{align}
We also write $T(\theta;g) \triangleq T(F_\theta;g)$ for $\theta \in \Theta$.
The statistic $\hat T_n$ serves as an estimator of $T(\theta;g)$ provided that $J_n$ converges to $J$ in some proper sense.



The local robustness of $L$-functionals can be measured by  influence functions. Denote
\(F_{\theta,\epsilon,z}=(1-\epsilon)F_\theta+\epsilon\delta_z\), where $\delta_z$ is the point mass at $z$. The influence function of $T(F_\theta;g)$ is
\[
    \operatorname{IF}(z;T,F_\theta)
    =
    \lim_{\epsilon\downarrow0}
    \frac{T(F_{\theta,\epsilon,z};g)-T(F_\theta;g)}{\epsilon},
\]
whenever the limit exists. The gross-error sensitivity  $\gamma^*(T,F_\theta) = \sup_{z}\left|\operatorname{IF}(z;T,F_\theta)\right|$ further 
measures the largest first-order effect that an infinitesimal contamination at any single point can have on an estimator.
The robustness is then quantified
under the following mild conditions.
\begin{assumption}
\label{ass:J}
$J:(0,1]\to\mathbb R_+$ is continuous.
For each $\theta\in\Theta$, $h_\theta(t)=g(F_\theta^{-1}(t))$ is continuous and of locally bounded variation on $(0,1)$.
Moreover, for some $\alpha,\beta\geq0$, 
\begin{enumerate}
    \item[(a)]
    $\sup_{\theta\in\Theta, t\in (0,1]}  |h_\theta(t)|/t^\alpha < \infty$,
    \item[(b)]
    $\sup_{t\in (0,1]}  J(t) / t^{-\beta} <\infty $,
    \item[(c)]
    $\sup_{\theta\in\Theta}\int_0^1 t^{-\beta}|\diff  h_\theta|(t)<\infty$.
\end{enumerate}
\end{assumption}

Assumption~\ref{ass:J} is imposed directly on the quantile-scale function
\(h_\theta\) and the score function \(J\), and can be satisfied via appropriately choosing $g$ and $J$.
Conditions (a) and (b) ensure
polynomial decay rates near zero and allow for unbounded score functions.
Condition (c)
is a weighted total-variation condition ensuring the stability of the functional under perturbations of the underlying distribution.

\begin{proposition}
\label{prop:if-lfunctional}
Suppose that
$F_\theta$ is continuous and strictly increasing on $\mathbb R$ for any $\theta\in\Theta$, and
Assumption~\ref{ass:J} holds with $\beta<\alpha+1$.
Then,
\[
\operatorname{IF}(z;T,F_\theta)
=
\int_{(0,F_\theta(z)]} tJ(t)\diff  h_\theta(t)
-
\int_{(F_\theta(z),1)} (1-t)J(t)\diff  h_\theta(t),
\]
and the gross-error sensitivity satisfies
\(
\gamma^*(T,F_\theta) 
\le
\int_0^1 J(t)|\diff  h_\theta|(t)
<\infty .
\)
\end{proposition}


\begin{example}
\label{eg:J-choice}
Under the max-location model, consider $J(t) = t^{-1}$. Then,  \eqref{eq:L-func} becomes
\begin{align}
\label{eq:L-func-theta}
    T(\theta;g) &= \int   \frac{g}{F_{\theta}} \diff F_{\theta}
    =\sum_{\ell=1}^k \int  \frac{g(x+\theta_\ell)}{F(x)} \diff F(x) \triangleq \sum_{\ell =1}^k t(\theta_\ell;g),
\end{align}
which takes a symmetric and additive form in $\theta$, leading to more tractable optimization. Also, robustness of the $L$-functional is ensured with appropriate $g$ according to Proposition~\ref{prop:if-lfunctional}. 
\end{example}

\subsection{Generalized method of L-estimation}

Next, we turn to estimation of the  location parameter.
Let $\bfg=(g_1,...,g_m)$ be a vector of $m$ functions on $\reals$. Define
$T(\theta,\bfg) = \pth{ T(F_{\theta},g_1), \ldots, T(F_{\theta},g_m)}$ and $\hat T_n = \hat T_n(\bfg) = (\hat T_n(g_1), \ldots, \hat T_n(g_m))$ be the corresponding $L$-estimator in \eqref{eq:hat_Tn}.
Consider the objective
\begin{align}
\label{eq:Q_n}
     Q_n(\theta;\bfg,W_n) \triangleq  (\hat T_n - T(\theta,\bfg))^\top W_n  (\hat T_n - T(\theta,\bfg)),
\end{align}
where $W_n\in \reals^{m \times m}$ is a positive semi-definite matrix that may depend on $n$. 
Provided that \(\hat T_n\) is a consistent estimator of \(T(\theta^*,\bfg)\), \(Q_n\) is approximately zero at \(\theta=\theta^*\).
Define the \textit{generalized method of \(L\)-estimation} (GML) estimator of \(\theta^*\) by
\begin{align}
    \label{eq:GML-program}
   \hat \theta \in \argmin_{\theta \in \Theta} \ Q_n(\theta;\bfg,W_n).
\end{align}
Since the objective~\eqref{eq:Q_n} depends on the noise distribution \(F\) only through \(T(F_\theta;\mathbf g)\), it requires only an evaluable map \(\theta\mapsto T(F_\theta;\mathbf g)\) rather than the closed-form expression for \(F\).

The formulation of GML is in the spirit of the \textit{Generalized Method of Moments} (GMM) \citep{hansen1982gmm} widely used in econometrics and statistics.
In a parametric model with population moment vector $m(\theta^*)$ and its estimator $\hat m$, GMM estimates $\theta^*$ by minimizing the quadratic form $(\hat m - m(\theta))^\top W_n (\hat m - m(\theta))$.  
In contrast, GML constructs estimating equations from \(L\)-statistics rather than raw moments, which is flexible through \(L\)-functionals over a broad class of test functions under mild regularity conditions.
Using multiple linearly independent functionals with diverse shapes could further improve identification and estimation efficiency.
Related approaches include quadratic inference functions \citep{qu2000} and the generalized \(L\)-moment estimator used in  \citep{ALVAREZ2025106101}, whose criterion differs from~\eqref{eq:Q_n}.

\section{Asymptotic guarantees}
\label{sec:theory}
In this section, we establish the asymptotic guarantees of GML. 
To begin with, we provide basic results on the asymptotic normality of $L$-statistics. 
Define $\calH_g= \{h_\theta = g\circ F_{\theta}^{-1} | \theta\in\Theta\}$, and denote $\|a\|_{\calH_g} = \sup_{h\in \calH_g}
|\int_0^1 h(t)a(t) \diff t|$ as the seminorm induced by $\calH_g$. The following condition is imposed for  convergence of $J_n$ to $J$.
\begin{assumption}
\label{ass:Jn}
$J_n(t) = c_{n,i}$ if $(i-1)/{n} < t \leq {i}/{n}$ and $J_n(0) = c_{n,1}$ with $c_{n,i}\geq 0$, 
such that
\begin{enumerate}
    \item[(a)]
$\sup_n J_n(t)\leq c t^{-\beta}$, $t\in (0,1]$ for some universal $c>0$.
\item[(b)] $J_n$ converges to $J$ locally uniformly in $(0,1)$, that is, for any \(t_0\in(0,1)\), there exists \(\delta=\delta(t_0)>0\)
such that \((t_0-\delta,t_0+\delta)\subset(0,1)\) and 
\( \lim_{n\to\infty} \sup_{t\in(t_0-\delta,t_0+\delta)}
|J_n(t)-J(t)|=0.
\)
\item[(c)] 
$n^{1/2}\|J_n-J\|_{\calH_g}\to 0$ as $n\to\infty$.

\end{enumerate}
\end{assumption}

\begin{example}[Example~\ref{eg:J-choice} continued]
Consider $J$ specified in Example~\ref{eg:J-choice} and any $g$ satisfying Assumption~\ref{ass:J} with $\alpha=\beta=1$.
Define $J_n$ by $c_{n,i} = J(i/n) = {n}/{i}$. Assumption~\ref{ass:Jn}(c) holds 
by directly computing the integral of $h_\theta |J_n-J|$ in each $((i-1)/n, i/n]$. Then, \eqref{eq:hat_Tn} becomes 
\begin{align}
\label{eq:hat_T_n_1_i}
    \hat T_n= \sum_{i=1}^n \frac{g(X_{(i)})}{i}.
\end{align}
The weights $i^{-1}$ emphasize lower order statistics, which are valuable in the sense of probing the lower-tail region of the population where components with smaller location leave a more visible contribution.
In contrast, outliers in the upper tail receive vanishing weights for robustness.

\end{example}


\begin{theorem}
\label{thm:L-an}
Let $X_1,\ldots,X_n\iiddistr F_{\theta^*}$ for a fixed $\theta^*\in\Theta$. Suppose that Assumptions~\ref{ass:J} and~\ref{ass:Jn} hold for $g,J$, and $J_n$, with constants $\alpha,\beta\ge 0$ satisfying $\beta<\alpha+\frac{1}{2}$. Then,
    \begin{align*}
        n^{1/2} (\hat T_n - T(\theta^*,g)) \convd N(0,\sigma_{\theta^*}^2), 
    \end{align*}
    where
    $\sigma_{\theta^*}^2 = \iint_{(0,1]^2} (s\wedge t -st) J(s)J(t)  \diff h_{\theta^*}(s)  \diff h_{\theta^*}(t)<\infty.$
\end{theorem}
The proof essentially follows \citep{Sho72} based on arguments of the uniform empirical process. We defer all proof details of results in this section to Appendix B.

Next, we establish the consistency and asymptotic properties of the GML estimator.
We impose the following assumptions:


\begin{assumption}
\label{ass:A3}
    The parameter space $\Theta$ is compact, and $\Theta \subset \reals^k_{{\uparrow}}$. 
\end{assumption}

\begin{assumption}
\label{ass:A4}
$T(\theta,\bfg)$ is continuously differentiable in $\theta$ and uniformly bounded for $\theta\in\Theta$. For any $\theta,\theta'\in
\Theta$, $T(\theta,\bfg) = T(\theta',\bfg)$ implies $\theta=\theta'$.
\end{assumption}

\begin{assumption}
\label{ass:A5}
   $W_n$ is positive semi-definite such that $W_n\convp W$ for a positive definite matrix $W$.
\end{assumption}

\begin{assumption}
\label{ass:A6}
    $\|\hat T_n - T(\theta^*,\bfg)\|_\infty \convp 0$.
\end{assumption}

\begin{assumption}
\label{ass:A7}
Denote $G(\theta,\bfg) = {\partial T(\theta,\bfg)}/{\partial \theta} \in \reals^{m\times k}$. For
  $G=G\left(\theta^*,\bfg\right)$, $\operatorname{rank}(G)=k$.
\end{assumption}

Assumption~\ref{ass:A4} imposes global identifiability at the functional level, in the sense that the GML objective depends on \(\theta\) only through \(T(\theta,\bfg)\). 
A necessary condition is the model identifiability, which can be ensured by Proposition~\ref{prop:identify}.
Moreover, recovering \(\theta\) uniquely from \(T(\theta,\bfg)\) requires sufficiently informative test functions. The number of test functions should be no smaller than the parameter dimension (\ie, \(m\ge k\)), and the resulting functionals should be linearly independent to avoid redundancy. 
Assumption~\ref{ass:A6} 
requires consistency of the vector of \(L\)-estimators.
It also follows from the stronger asymptotic normality result in Theorem~\ref{thm:L-an} if each \(g_j\) satisfies the assumptions therein.
Assumption~\ref{ass:A7} further extends the global identifiability condition to a first-order local version in terms of the gradient at $\theta^*$.
Similar conditions are standard in the asymptotic analysis of GMM estimators \citep{hansen1982gmm}.

\begin{theorem}
\label{thm:gml-consistency}
Let $X_1, \ldots, X_n$ be \iid\ from \eqref{eq:model} with true parameter $\theta^* = (\theta^*_1, \ldots, \theta^*_k) \in \Theta$. 
Under Assumptions~\ref{ass:A3}--\ref{ass:A6},  $\hat{\theta} \convp \theta^*$.
\end{theorem}


The following theorem establishes the asymptotic normality of the GML estimator, and identifies
the minimum asymptotic covariance matrix in the Loewner order (\ie, $A \preceq B$ for  symmetric $A,B$ if $B-A$ is positive semi-definite).

\begin{theorem}
    \label{thm:gml-an}
    Suppose that $\theta^*$ is in the interior of $\Theta$, Assumptions~\ref{ass:J} and~\ref{ass:Jn} hold for each $g_1,\ldots,g_m$ given $J,J_n$ and $\alpha,\beta\ge 0$ with $\beta<\alpha+1/2$, and Assumptions~\ref{ass:A3}, \ref{ass:A4}, \ref{ass:A5}, and \ref{ass:A7} hold. Then, 
    \begin{align}
    \label{eq:gml-an}
    n^{1/2}\left(\hat{\theta}-\theta^*\right) \xrightarrow{\diff} N\left[0,\left(G^\top W G\right)^{-1} G^\top W \Sigma W G\left(G^\top W G\right)^{-1}\right],
    \end{align}
where $G=G(\theta^*)$, and $\Sigma = \Sigma(\theta^*,\bfg)$ is defined by 
\begin{align}
\label{eq:an_Sigma}
    \Sigma_{jk}=\iint_{(0,1]^2}
(s\wedge t-st)J(s)J(t)\diff(g_j\circ F_{\theta^*}^{-1})(s) \diff(g_k\circ F_{\theta^*}^{-1})(t).
\end{align}
Moreover, if $\Sigma$ is nonsingular, the minimum asymptotic covariance matrix is $(G^\top \Sigma^{-1} G)^{-1}$ by setting $W = \Sigma^{-1}$.
\end{theorem}

The optimal weight matrix and asymptotic covariance characterized by Theorem~\ref{thm:gml-an} depend on the unknown $\theta^*$. 
A widely used approach for constructing minimum-variance estimators is the \textit{two-step} procedure, which first obtains a consistent estimate and then improves efficiency by updating the weighting matrix.
In the first step, an initial estimator $\hat{\theta}^{(0)}$ is obtained by optimizing $Q_n(\theta; \bfg, I_m)$ in \eqref{eq:GML-program}. 
The second step further optimizes $Q_n(\theta; \bfg, \Sigma^{-1}(\hat{\theta}^{(0)},\bfg))$ for the final output $\hat{\theta}$. 
This two-step procedure is standard in the GMM literature \citep{hansen1982gmm} and admits a  multi-step extension by iterating the procedure several times to improve finite-sample performance.

Given $\hat{\theta}$ with the  minimum asymptotic covariance guarantee, we define $\hat{G}$ and $\hat{\Sigma}$ by substituting $\hat{\theta}$ for $\theta^*$ in $G$ and $\Sigma$. 
Theorem~\ref{thm:gml-an} then implies that an approximate $100(1-\delta)\%$ confidence interval for $\theta^*_r$, $r=1,\ldots,k$ is
\[
\left[ \hat{\theta}_r - z_{1-\delta/2} \pth{\frac{[(\hat{G}^\top \hat{\Sigma}^{-1} \hat{G})^{-1}]_{rr}}{n}}^{1/2}, \;\; 
       \hat{\theta}_r + z_{1-\delta/2} \pth{\frac{[(\hat{G}^\top \hat{\Sigma}^{-1} \hat{G})^{-1}]_{rr}}{n}}^{1/2} \right],
\]
where $z_{1-\delta/2}$ denotes the $1-\delta/2$ quantile of the standard Gaussian distribution.

\section{Numerical experiments}
\label{sec:exp}
In this section, we present the simulation results.
The choice of test functions in $\mathbf g$ is crucial for the numerical performance of GML.
In this regard, we design a selection criterion of test functions and
incorporate it into the two-step estimation procedure. 
Let $\calH$
be a collection of candidate test functions, and fix \(J(t)=t^{-1}\).
The procedure is as follows.
\begin{enumerate}
    \item Compute a preliminary estimate $\hat \theta^{(1)}$ of the true parameter.
    \item Update the functionals by minimizing the trace of associated asymptotic covariance: 
    \begin{align}
    \label{eq:gj-optim}
     \bfg^* \in  \argmin_{\bfg \in \calH^m} \operatorname{tr} [(G(\hat \theta^{(1)},\bfg)^\top \Sigma^{-1}(\hat \theta^{(1)},\bfg) G(\hat \theta^{(1)},\bfg))^{-1}].
    \end{align}
Smaller values of the trace objective correspond to more informative test functions.
    \item Finally, obtain the output $\hat\theta$ using two-step estimation with $\bfg=\bfg^*$.
\end{enumerate}
While the asymptotic theory above treats \(\mathbf g\) as fixed, our implementation selects \(\mathbf g\) adaptively. Specifically, this selection is implemented using a data-driven greedy scheme that sequentially adds the candidate minimizing the trace objective.
Possible singularities are handled numerically using ridge regularization and Moore--Penrose inverses.
See Appendix D for additional details.

\begin{figure}
    \centering
    \includegraphics[width=0.9\linewidth]{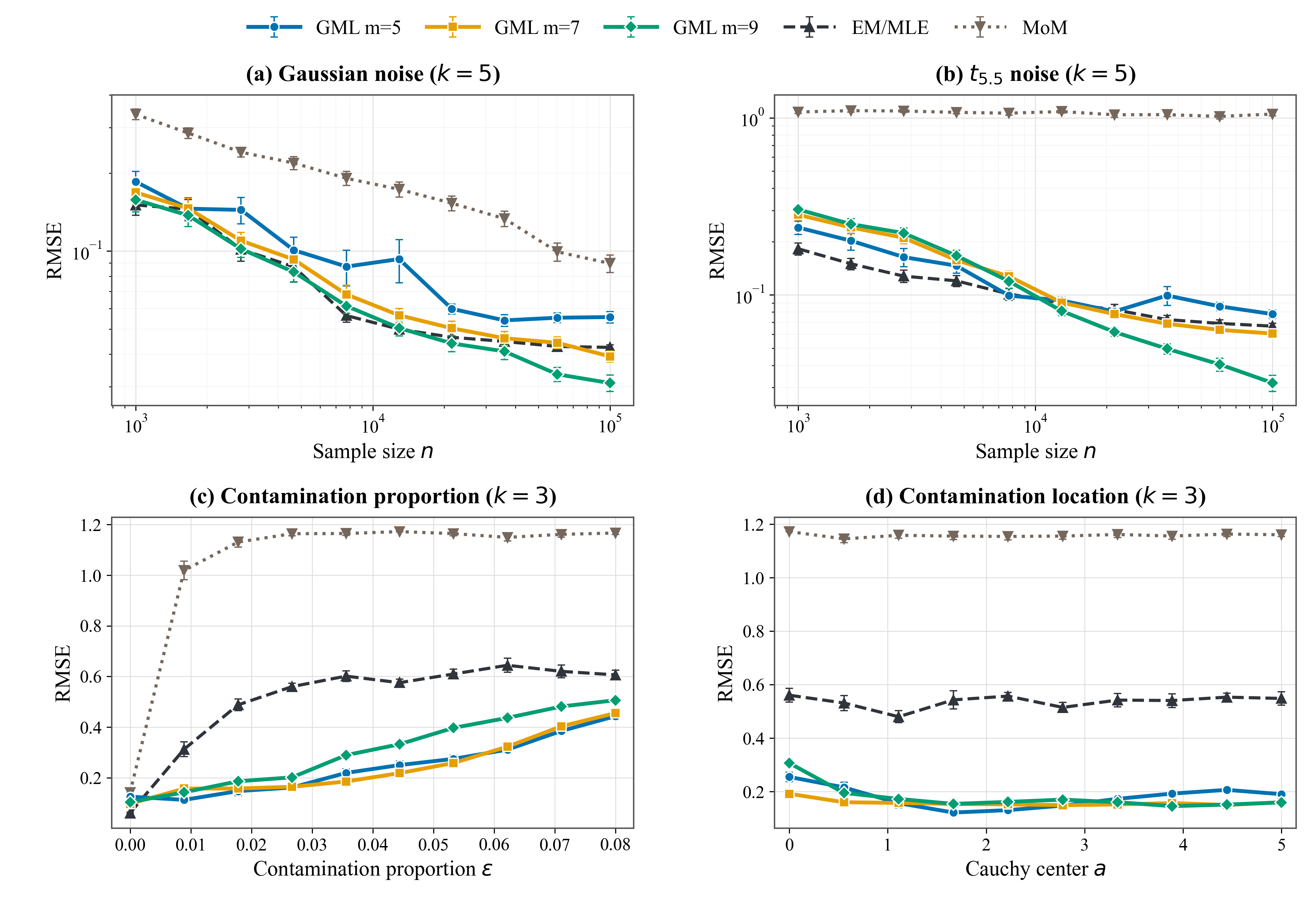}
    \caption{Simulation results.
    Coloured solid lines correspond 
to GML estimators with \(m=5,7,9\). The black and brown lines correspond to MLE and MoM, respectively.}
    \label{fig:fig-1}
\end{figure}


Figure~\ref{fig:fig-1} summarizes the simulation results. The true location parameters are fixed at equally spaced points in \([-0.75,0.75]\). 
The GML estimators are computed using smooth test functions selected from a finite candidate class satisfying the assumptions.
We compare against two baselines: the method of moments (MoM) estimator and the maximum likelihood estimator (MLE) with EM implementation \citep{dempster1977maximum}. 
We report root mean squared  errors (RMSE) over 50 Monte Carlo replications.
Panels (a) and (b) consider standard Gaussian noise and heavier-tailed Student-\(t(5.5)\) noise with sample size \(n\) ranging from \(10^3\) to \(10^5\). 
GML uniformly outperforms MoM across the reported sample sizes and becomes competitive with MLE as the sample size increases, with particularly pronounced gains over MoM under $t_{5.5}$ noise.
Increasing \(m\) further improves large-sample accuracy, with \(m=9\) attaining the smallest RMSE under both regimes. 
Moreover, MLE incurs substantially higher computational cost due to EM iterations (up to 10--50 times slower than GML when \(n = 10^5\); see Figure 2 in Appendix D).
Panels (c) and (d) examine robustness under Huber-type contamination under $k=3$. Specifically, the data are generated from  the contaminated population
\(
(1-\epsilon)F_{\theta}+\epsilon\,\operatorname{Cauchy}(a,1)
\), while all estimators are still computed under \(F_{\theta}\). Panel (c) fixes \(a=1\) and varies the contamination proportion \(\epsilon\), whereas Panel (d) fixes \(\epsilon=0.02\) and varies the contamination centre \(a\). 
GML shows clear empirical robustness advantages across both contamination regimes, whereas the baseline methods deteriorate more rapidly as the contamination level increases.


\section{Non-asymptotic guarantees}
\label{sec:non-asymp}
In Section~\ref{sec:model}, we intuitively illustrate the U-shaped dependence of the estimation error on the noise variance. In this section, we further quantify this phenomenon by establishing minimax upper and lower bounds for the Gaussian max-location model $F_{\theta,\sigma}(x) = \prod_{j=1}^k \Phi_\sigma(x-\theta_j)$,
where $\sigma>0$ and $k\geq 2$ are known. 
Let $\Theta_{k,1} = [-1,1]^k\cap\reals^k_{\uparrow}$.
Define the minimax $L_2$ risk by
\begin{equation*}
r^\star_\sigma(n,k) = \inf_{\hat{\theta}} \sup_{\theta \in \Theta_{k,1}} \Expect (\|\hat \theta - \theta\|_2).
\end{equation*}
\begin{theorem}
    \label{thm:2-rates} 
Fix any $k\ge 2$.
There exist constants $C_1,C_2,c_1,c_2>0$ depending on $k$ such that
\begin{align*}
       C_1[1 \wedge \sigma ({n^{-1/(2k)} +  e^{c_1\sigma^{-2}}}n^{-1/2})] \leq r^\star_\sigma(n,k) \leq C_2[1 \wedge \sigma ({n^{-1/(2k)} +  e^{c_2\sigma^{-2}}}n^{-1/2})].
\end{align*} 
\end{theorem}

Theorem~\ref{thm:2-rates} provides non-asymptotic upper and lower bounds for the minimax risk. 
For moderate noise levels $(\log n)^{-1}\ll \sigma^2 \ll n^{1/k}$, the minimax rate $\sigma n^{-1/(2k)}$ is slower than the parametric rate, where the worst case occurs when all components substantially overlap. 
An analogous phenomenon also appears in the estimation rate of Gaussian mixtures \citep{WY19}. 
In contrast, the minimax risk is bounded away from zero if the noise level is either too small (\ie, $\sigma^2 \ll (\log n)^{-1}$) or too large (\ie, $\sigma^2\gg n^{1/k}$). The proof details are provided in Appendix~C. Additional experiments in Appendix~D illustrate the two-sided deterioration in GML performance.



%% file: Biometrika2025/appendix.tex
\appendix
\appendixone

\section{Proofs of results from Section~\ref{sec:model}}

\subsection{Notations}
We adopt the following notations. 
Let $[k]= \{1, \dots , k\}$ for $k \in \naturals$.
 Denote $\|\cdot\|$ as the Euclidean norm for vectors or spectral norm for matrices, and $\|\cdot\|_q$ as the $L_q$ norm for vectors.
For $x, y \in \reals$, $x \vee y \triangleq \max\{x, y\}$ and 
$x \wedge y \triangleq \min\{x, y\}$. 
For a function \( g\) defined on \([0,1]\), we define the \( L_q \) norm as \(\|g\|_q \triangleq (\int_{[0,1]} |g(x)|^q \, \mathrm{d}x )^{1/q}\) for \( 1 \leq q < \infty \), the \( L_\infty \) norm as \(\|g\|_{\infty} \triangleq \sup_{x \in [0,1]} |g(x)|\).
Denote $A^+$ as the Moore--Penrose pseudo inverse of a matrix $A$.
For two positive sequences ${a_n}$ and ${b_n}$, write $a_n \lesssim b_n$ or $a_n = O(b_n)$ when $a_n \leq Cb_n$ for some absolute constant $C > 0$, $a_n \gtrsim b_n$ or $a_n = \Omega(b_n)$ if $b_n \lesssim a_n$, and $a_n \asymp b_n$ or $a_n =\Theta (b_n)$ if both $b_n \gtrsim a_n$ and $a_n \gtrsim b_n$ hold. 
We write $a_n=O_\alpha(b_n)$ and $a_n \lesssim_\alpha b_n$ if $C$ may depend on parameter $\alpha$. 
For a random sequence $X_n$ and a positive deterministic sequence $a_n$, we write $X_n=O_p(a_n)$ if $\|X_n\|/a_n$ is bounded in probability, i.e., for every $\epsilon>0$ there exists $M_\epsilon<\infty$ such that $\limsup_{n\to\infty}\pbb(|X_n|>M_\epsilon a_n)\le \epsilon$; and write $X_n=o_p(a_n)$ if $|X_n|/a_n \convp 0$.
For probability measures $P$ and $Q$, we write $\TV(P,Q)$, $\KL(P\|Q)$, and $\chi^2(P\|Q)$ for the total variation distance, Kullback–Leibler divergence, and chi-square divergence, respectively.

\subsection{Proof of Proposition~\ref{prop:identify}}



\begin{proof}[\of Proposition \ref{prop:identify}]
It suffices to show that $F_\theta = F_{\theta^\prime}$ implies $\theta = \theta^\prime$. Taking
logarithms yields that
\[
    \sum_{i=1}^k \ell(x-\theta_i)
    =
    \sum_{i=1}^{k'} \ell(x-\theta_i')
    \qquad \text{for all } x\in\mathbb R .
\]
Rearranging the terms gives a finite linear relation
\[
    \sum_{j=1}^N c_j \ell(x-a_j)=0,
    \qquad x\in\mathbb R,
\]
where \(a_1,\ldots,a_N\) are distinct elements among the coordinates of  $\theta$ and $\theta'$, and 
$c_j
=
|\{i\in[k]:\theta_i=a_j\}|-|\{i\in[k']:\theta'_i=a_j\}|$.
It suffices to show that all $c_j=0$. Let $h=\ell^{(m)}$. Taking the \(m\)th weak derivative gives $ \sum_{j=1}^N c_j h(x-a_j) = 0$. Let $\hat h(t)=\int e^{-itx} h(x) \diff x$ denote the Fourier transform of \(h\in L^1(\mathbb R)\). We have
\[
    \hat h(t)\sum_{j=1}^N c_j e^{-it a_j}=0,
    \qquad t\in\mathbb R .
\]
Since \(h\not\equiv0\) a.e., the uniqueness theorem for Fourier transforms implies
that \(\hat h\) is not identically zero. As \(\hat h\) is continuous,
there exists a nonempty open interval \(I\subset\mathbb R\) such that
\(\hat h(t)\ne0\) for all \(t\in I\). Hence, $\sum_{j=1}^N c_j e^{-it a_j}=0$ for $t\in I$. Since
the left-hand side is analytic, we have $\sum_{j=1}^N c_j e^{-it a_j}\equiv 0$ for $t\in\mathbb R$.
Differentiating this identity \(r=0,\ldots,N-1\) times at \(t=0\) gives
\[
    \sum_{j=1}^N c_j (-ia_j)^r=0,
    \qquad r=0,\ldots,N-1 .
\]
Since the \(a_j\)'s are distinct, the Vandermonde matrix
\((a_j^r)_{0\le r\le N-1,\,1\le j\le N}\) is nonsingular. Thus
\[
    c_1=\cdots=c_N=0,
\]
which gives the desired result.
\end{proof}

\subsection{Proof of Proposition~\ref{prop:if-lfunctional}}

\begin{proof}[\of Proposition \ref{prop:if-lfunctional}]
Fix $\theta\in\Theta$ and $z\in\mathbb R$. Abbreviate
$F_\epsilon=F_{\theta,\epsilon,z}
=(1-\epsilon)F_\theta+\epsilon\delta_z$, let
$h_\theta=g\circ F_\theta^{-1}$, and set $u=F_\theta(z)$.
Since $F_\theta$ is a continuous and strictly increasing c.d.f.\ on
$\mathbb R$, we have
\[
0<u<1,\qquad F_\theta^{-1}(u)=z,
\qquad h_\theta(u)=g(z).
\]
By the definition of the generalized inverse, we have
\[
F_\epsilon^{-1}(t)=
\begin{cases}
F_\theta^{-1}\!\left(\dfrac{t}{1-\epsilon}\right),
&0<t\leq(1-\epsilon)u,\\[6pt]
z,
&(1-\epsilon)u<t\leq(1-\epsilon)u+\epsilon,\\[6pt]
F_\theta^{-1}\!\left(\dfrac{t-\epsilon}{1-\epsilon}\right),
&(1-\epsilon)u+\epsilon<t<1.
\end{cases}
\]
Then,
\begin{align*}
T(F_\epsilon;g)
&=
\int_0^{(1-\epsilon)u}
h_\theta\!\left(\frac{t}{1-\epsilon}\right)J(t)\diff t 
+
h_\theta(u)
\int_{(1-\epsilon)u}^{(1-\epsilon)u+\epsilon}J(t)\diff t 
+
\int_{(1-\epsilon)u+\epsilon}^{1}
h_\theta\!\left(\frac{t-\epsilon}{1-\epsilon}\right)J(t)\diff t.
\end{align*}
Then, we have the representation
\[
    T(F_\epsilon;g)-T(F_\theta;g)
    =
    A_\epsilon+B_\epsilon,
\]
where
\begin{align*}
A_\epsilon
&=
\int_0^{(1-\epsilon)u}
h_\theta\!\left(\frac{t}{1-\epsilon}\right)J(t)\diff t
+
h_\theta(u)\int_{(1-\epsilon)u}^{u}J(t)\diff t
-
\int_0^u h_\theta(t)J(t)\diff t,
\\
B_\epsilon
&=
h_\theta(u)\int_u^{(1-\epsilon)u+\epsilon}J(t)\diff t
+
\int_{(1-\epsilon)u+\epsilon}^{1}
h_\theta\!\left(\frac{t-\epsilon}{1-\epsilon}\right)J(t)\diff t
-
\int_u^1 h_\theta(t)J(t)\diff t .
\end{align*}
For $A_\epsilon$, using Fubini's theorem yields that
\begin{align*}
    A_\epsilon &= \int_0^u \left[
h_\theta \left(\min\left\{\frac{t}{1-\epsilon},u\right\}\right)
-
h_\theta(t)
\right]J(t) \diff t \\
&= \int_0^u \int_{(t,\min\{t/(1-\epsilon),u\}]} \diff h_\theta(s) J(t) \diff t \\
&= \int_{(0,u]}
\left[
\int_{(1-\epsilon)s}^{s}J(t)\diff t
\right]\diff h_\theta(s).
\end{align*}
By Assumption~\ref{ass:J} and the dominated convergence theorem, we have as $\epsilon\to 0$,
\[
\frac{A_\epsilon}{\epsilon}
=
\int_{(0,u]}
\left[
\frac{1}{\epsilon}
\int_{(1-\epsilon)s}^{s}J(t)\diff t
\right]\diff h_\theta(s) \to
    \int_{(0,u]} sJ(s)\diff h_\theta(s).
\]
Similarly, for $B_\epsilon$ we have
\[
B_\epsilon
=
\int_u^1
\left[
h_\theta\!\left(\max\left\{u,\frac{t-\epsilon}{1-\epsilon}\right\}\right)
-
h_\theta(t)
\right]J(t)\diff t 
= -\int_{(u,1)}
\left[
\int_s^{\epsilon+(1-\epsilon)s}J(t)\diff t
\right]\diff h_\theta(s),
\]
and therefore
\[
\frac{B_\epsilon}{\epsilon}
=
-
\int_{(u,1)}
\left[
\frac{1}{\epsilon}
\int_s^{\epsilon+(1-\epsilon)s}J(t)\diff t
\right]\diff h_\theta(s) \to -
    \int_{(u,1)}(1-s)J(s)\diff h_\theta(s).
\]
Combining the limits of $A_\epsilon/\epsilon$ and $B_\epsilon/\epsilon$, we obtain
\[
\operatorname{IF}(z;T,F_\theta)
=
\int_{(0,u]} tJ(t)\diff h_\theta(t)
-
\int_{(u,1)}(1-t)J(t)\diff h_\theta(t).
\]
Since $J(t)\geq 0$, by Assumption~\ref{ass:J} we have 
\begin{align*}
   \gamma^*(T,F_\theta)
\leq 
\int_{(0,u]} tJ(t)|\diff  h_\theta|(t)
+
\int_{(u,1)}(1-t)J(t)|\diff  h_\theta|(t) \leq 
\int_{0}^1 J(t)|\diff  h_\theta|(t)<\infty.
\end{align*}
\end{proof}

\section{Proofs of results from Section~\ref{sec:theory}}

\subsection{Proof of Theorem~\ref{thm:L-an}}

Let $\xi_{n,1},\ldots,\xi_{n,n}$ be $n$ \iid\ random variables on probability space $(\Omega, \calF, P)$ that follows the uniform distribution on $[0,1]$. Call a process $U=U(t), t\in[0,1]$ the Brownian bridge on $\Omega$ if it is a Gaussian process with $\Expect U(t)= 0$ and $\Expect U(t)U(s) = s\wedge t -st$.
We also abbreviate $(\xi_{1},\ldots,\xi_{n})=(\xi_{n,1},\ldots,\xi_{n,n})$ for any given $n$.
Denote $\Gamma_n$ as the empirical distribution of $\xi_{1}, \ldots, \xi_{n}$, and the uniform empirical process as $U_n(t) \triangleq n^{1/2} (\Gamma_n(t) - t)$. Define the function class
\begin{align*}
    \calQ^* = \{ q:[0,1]\mapsto \reals | q \text{ increasing on }  (0,\tfrac{1}{2}], q(t)= q(1-t), \text{ and } \int_0^1 q^{-2}(t) \diff t < \infty \}.
\end{align*}

The following lemma provided in \cite[Appendix A]{Sho72} establishes the convergence of some special $U_n$ to $U$.
\begin{lemma}
\label{lem:bb_convergence}
There exists a triangular array of row-independent $\Unif(0, 1)$ random variables $\{\xi_{n,1},\ldots,\xi_{n,n}\}$ and a Brownian bridge $U$ such that
\begin{enumerate}
    \item[(a)] $\sup_{0<t<1} {|U_n(t) - U(t)|} \convas 0$,
    \item[(b)] $\sup_{0<t<1} {|U_n(t) - U(t)|}/{q(t)} \convp 0$ for any function $q \in \calQ^*$,
    \item[(c)] $\sup_{0<t<1} |U_{n} (t)/ q(t)|= O_p(1)$ and $ \sup_{0<t<1}|U(t)/ q(t)|= O_p(1)$.
\end{enumerate}
\end{lemma}


\begin{lemma}\cite[Inequality 10.4.1]{shorack2009empirical}
\label{lem:gamman-id}
     Given any $\epsilon >0$, there exists $0< M = M_\epsilon < 1$ and $A_{n,\epsilon}\subset \Omega$ having $P(A_{n,\epsilon}) > 1 - \epsilon$ on which
     \begin{enumerate}
         \item[(a)]  $1 -(1-t)/M\leq \Gamma_n (t) \leq t/M$ for $0<t<1$;
         \item[(b)] $Mt < \Gamma_n(t)$ for all $t$ such that $0<\Gamma_n (t)$;
         \item[(c)] $\Gamma_n(t)< 1-M(1-t)$ for all $t$ such that $\Gamma_n(t)<1$;
         \item[(d)] $\|\Gamma_n-Id\|_\infty \leq \epsilon$ if $n>n_\epsilon$ for some $n_\epsilon>0$.
     \end{enumerate}
\end{lemma}


\begin{proof}[\of Theorem~\ref{thm:L-an}]
    Define $\psi_n(t)= -\int_{t}^1 J_n(s) \diff s$ for $t\in[0,1]$, such that $\diff \psi_n = J_n\diff t$ and $\frac{1}{n} c_{n,i} = \psi_n(\frac{i}{n}) - \psi_n(\frac{i-1}{n})$, $i\in[n]$. 
    By the inverse transform representation and the continuity of $F_\theta$, it suffices to work on a probability space on which \(X_{(i)} = F_\theta^{-1}(\xi_i)\), where $0\leq\xi_1\leq\cdots\leq\xi_n\leq1$ are the order statistics of $n$ independent $\Unif(0, 1)$ random variables.
    Then, we have
    \begin{align*}
    \hat T_n &= \frac{1}{n} \sum_{i=1}^n  c_{n,i}g(X_{(i)}) = \sum_{i=1}^n  g(X_{(i)}) (\psi_n(\frac{i}{n}) - \psi_n(\frac{i-1}{n})) \\
    & = -\psi_n(0)g(X_{(1)}) - \sum_{i=1}^{n-1} \psi_n(\frac{i}{n}) (g(X_{(i+1)}) - g(X_{(i)})) \\ 
    & = - \psi_n(0)h_\theta(\xi_{1}) - \sum_{i=1}^{n-1} \psi_n(\Gamma_n(\xi_i)) ( h_\theta(\xi_{i+1}) - h_\theta(\xi_{i}) ) \\ 
    & = - \psi_n(0)h_\theta(\xi_{1}) - \int_{\xi_{1}}^{\xi_{n}} \psi_n(\Gamma_n) \diff h_\theta.
    \end{align*}
Denote $\mu_n \triangleq \int_0^1 h_\theta J_n \diff t$.
By Assumption~\ref{ass:Jn}, $n^{1/2}(\mu_n- T(F_\theta,g))\to 0$. It suffices to prove 
\begin{align}
    \label{eq:AN-1}
    n^{1/2}(\hat T_n - \mu_n) \convd N(0,\sigma^2).
\end{align}
By the decomposition
\begin{align*}
    \mu_n &= \int_{\xi_1}^{\xi_n} h_\theta  \diff \psi_n + \int_{[0,1]\setminus [\xi_1,\xi_n)} h_\theta \diff \psi_n = - \int_{\xi_1}^{\xi_n}  \psi_n \diff h_\theta  + \psi_n h_\theta \vert_{\xi_1}^{\xi_n} + \int_{[0,1]\setminus [\xi_1,\xi_n)} h_\theta \diff \psi_n,
\end{align*}
we have that 
\begin{align}
\label{eq:AN_decomp}
     n^{1/2}(\hat T_n - \mu_n)   =  -(S_n + \gamma_{n,1} + \gamma_{n,2} + \gamma_{n,3}),
\end{align}
where
\begin{align*}
    \gamma_{n,1} &= n^{1/2} h_\theta(\xi_1)(\psi_n(0)-\psi_n(\xi_1)), \quad 
    \gamma_{n,2} = n^{1/2} h_\theta(\xi_n) \psi_n(\xi_n), \quad \gamma_{n,3} = n^{1/2}\int_{[0,1]\setminus [\xi_1,\xi_n)} h_\theta \diff \psi_n.
\end{align*}
Let $U_n(t) \triangleq n^{1/2} (\Gamma_n(t) - t)$. Define $R_n(t) \triangleq {(\psi_n(\Gamma_n(t))-\psi_n(t))}/{(\Gamma_n(t) - t)}$ if $\Gamma_n(t)\neq t$, and $R_n(t)=J_n(t)$ otherwise. Let $R_n^*(t) =\indc{t\in [\xi_1,\xi_n)} R_n(t)$. Then,
\begin{align*}
    S_n &= n^{1/2} \int_{\xi_{1}}^{\xi_{n}} (\psi_n(\Gamma_n) - \psi_n)  \diff h_\theta 
    \triangleq \int_{0}^{1} R_n^*U_n \diff h_\theta.
\end{align*}
{
\textit{Convergence of $S_n$.} 
Define $S=\int_{0}^{1} JU\diff h_\theta$, where $U$ is the Brownian bridge process. Then, $S$ is Gaussian with $\Expect S = 0$, and $\Expect S^2 = \sigma_\theta^2<\infty$. 
Applying Lemma~\ref{lem:gamman-id}, there exists an event $A_{n,\epsilon}$ such that $P(A_{n,\epsilon}) > 1 - \epsilon$ and $B(\Gamma_n(t)) \le C_1 B(t)$ under $A_{n,\epsilon}$ for some $C_1$ depending on $\beta$ and $\epsilon$.
To prove 
\begin{align}
\label{eq:Sn_to_S}
    S_n - S \convp 0,
\end{align} 
It suffices to show that for any fixed $\epsilon>0$,
\begin{align}
\label{eq:Sn_to_S_A}
    \Indc_{A_{n,\epsilon}} (S_n - S)  = \int_0^1 \Indc_{A_{n,\epsilon}} (R_n^*U_n -JU)  \diff h_\theta \convp 0.
\end{align}
 To prove \eqref{eq:Sn_to_S_A}, it is equivalent to show that for any subsequence, there exists a further subsequence $\{n_j\}$ along which $\Indc_{A_{n_j,\epsilon}} (S_{n_j} - S)\convas 0$.
Fix any arbitrary subsequence $\{n_j\}$. Denote $q(t)= [t(1-t)]^{1/2-\eta} \in \calQ^*$ for some $\eta\in(0,1/2)$. By Lemma~\ref{lem:bb_convergence}(b),
\(
\rho_q(U_n,U)\triangleq\|(U_n-U)/q\|_\infty \convp 0.
\) Then, there exists a further subsequence (still denoted by $\{n_j\}$ for convenience) such that \(
\rho_q(U_{n_j},U)\convas 0.
\)
Moreover, Lemma~\ref{lem:bb_convergence}(c) implies that $\rho_q(U,0)<\infty$ and $\rho_q(U_{n_j},0)<\infty$ almost surely. 

Then, we apply dominated convergence theorem along $\{n_j\}$.
By Assumptions~\ref{ass:J} and~\ref{ass:Jn}, we have $J_n(t)\vee J(t)\leq B(t) \triangleq C_0t^{-\beta}$ for some constant $C_0>0$.
Then, 
\begin{align*}
    |R_n^*(t)| \leq  \frac{|\psi_n(\Gamma_n(t))-\psi_n(t)|}{|\Gamma_n(t) - t|} \le
\frac{1}{|\Gamma_n(t)-t|}
\int_{t\wedge\Gamma_n(t)}^{t\vee\Gamma_n(t)}B(s)\diff s \leq B(t)\vee B(\Gamma_n(t)).
\end{align*}
Since $B(\Gamma_n(t)) \le C_1 B(t)$ under $A_{n,\epsilon}$, we have $\Indc_{A_{n,\epsilon}}|R_n^*(t)| \le C_1 B(t)$.
Therefore, almost surely we have
\begin{align*}
\Indc_{A_{n_j,\epsilon}}
|R_{n_j}^*(t)U_{n_j}(t)-J(t)U(t)| & \lesssim
 B(t)q(t).
\end{align*}
By Assumption~\ref{ass:J},
\(
\int_0^1 B(t)q(t)|\diff  h_\theta|(t)<\infty.
\) 
It remains to verify the pointwise convergence.  We have
\begin{align*}
   |\Indc_{A_{n_j,\epsilon}} (R_{n_j}^*U_{n_j} -JU)| &\leq\Indc_{A_{n_j,\epsilon}} (|R_{n_j}^*-J||U_{n_j}|+ |J(U_{n_j}-U)|)\\
   &\leq \Indc_{A_{n_j,\epsilon}} [ (|R_{n_j}^*-R_{n_j}| + |R_{n_j}-J|)  |U_{n_j}|+ |J(U_{n_j}-U)|] . 
\end{align*}
Fix any $t\in(0,1)$.
By Lemma~\ref{lem:bb_convergence}(a), $U_{n_j}(t)\convas U(t)$.

Since $\Gamma_{n_j}(t)-t = n_j^{-1/2}U_{n_j}(t)$ with $ U_{n_j}(t)< \infty$ a.s., we have $\Gamma_{n_j}(t)\convas t$.
Applying Borel--Cantelli lemma with the fact that
\(
\pbb(\xi_1>x) =\pbb(\xi_n<1-x)
= (1-x)^n
\), we have $\xi_1\convas 0$ and $\xi_n\convas 1$. Hence, $R_n^*(t)\convas R_n(t)$.
By Assumptions~\ref{ass:J} and~\ref{ass:Jn}, $J$ is continuous, and $J_n$ converges to $J$ uniformly in some neighbourhood $\calN(t)$ of $t$. 
For all large $j$, the interval between $t$ and $\Gamma_{n_j}(t)$ is contained in $\mathcal \calN(t)$ almost surely. Then,
\[
|R_{n_j}(t)-J(t)|
\le
\sup_{s\in \calN(t)}|J_{n_j}(s)-J(s)|
+
\sup_{s\in [t\wedge \Gamma_{n_j}(t), t\vee \Gamma_{n_j}(t)]}|J(s)-J(t)| \convas 0.
\]
Therefore,
\[
\Indc_{A_{n_j,\epsilon}}
|R_{n_j}^*(t)U_{n_j}(t)-J(t)U(t)|
\convas 0.
\]
Applying the dominated convergence theorem, we obtain
\[
\int_0^1
\Indc_{A_{n_j,\epsilon}}
|R_{n_j}^*U_{n_j}-JU|
|\diff  h_\theta|
\convas 0.
\]
Finally, we conclude that $S_n-S\convp 0$ by letting $\epsilon\to 0$.
}

\textit{Bounding the remainder $\gamma_{n,i}$.}
First, consider $\gamma_{n,1} = n^{1/2} h_\theta(\xi_1)(\psi_n(0)-\psi_n(\xi_1))$.
By Assumption~\ref{ass:Jn}(a), $c_{n,1}= J_n(t)\lesssim t^{-\beta}$ for any $t\in (0,1/n)$, which implies that $c_{n,1}\lesssim n^{\beta}$. With $\log_+(x)\triangleq 1\vee \log x$, we have
\begin{align*}
    |\psi_n(0)-\psi_n(\xi_1)| &\leq \pth{\int_0^{1/n}+\int_{1/n}^{\xi_1\vee 1/n}} J_n(t) \diff t \\ 
    &\lesssim \frac{c_{n,1}}{n} +  \int_{1/n}^{\xi_1\vee 1/n} t^{-\beta} \diff t \lesssim 
    \begin{cases}
        n^{\beta-1} + \log_+ (n\xi_1), & \beta = 1,\\
        n^{\beta-1} + \xi_1^{1-\beta}, & \beta \neq 1,
    \end{cases}  
\end{align*}
By Assumption~\ref{ass:J}(a), $h_\theta(\xi_1) \lesssim \xi_1^\alpha$.  
Then, $|\gamma_{n,1}| \lesssim n^{1/2}\xi_1^\alpha (n^{\beta-1} + \log_+ (n\xi_1))$ if $\beta=1$, and  $|\gamma_{n,1}| \lesssim n^{1/2}\xi_1^\alpha (n^{\beta-1} + \xi_1^{1-\beta})$ otherwise.
By the fact that $n\xi_1 \convd \operatorname{Exp}(1)$, we have $\xi_1= O_p(1/n)$.
Since $\beta<\alpha+1/2$, we obtain that $\gamma_{n,1}\convp 0$.
{
For $\gamma_{n,2} = n^{1/2} h_\theta(\xi_n) \psi_n(\xi_n)$, we have $h_\theta(\xi_n)\lesssim \xi_n^\alpha \leq 1$. 
Denote \(E_n=\{\xi_n>1/2\}\) such that \(P(E_n)=1-2^{-n}\to 1\). Under \(E_n\), Assumption~\ref{ass:Jn}(a) gives
\begin{align*}
|\psi_n(\xi_n)| = \int_{\xi_n}^{1} J_n(t) \diff t  \lesssim  \int_{\xi_n}^{1} t^{-\beta} \diff t
\leq 2^\beta  \int_{\xi_n}^{1}  \diff t \asymp 1-\xi_n. 
\end{align*}
Using $n(1-\xi_n) = O_p(1)$, we have $|\gamma_{n,2}| \lesssim n^{1/2}(1-\xi_n)\convp 0$.

Likewise, for $\gamma_{n,3}$,  we have that under \(E_n\), 
}
\begin{align*}
    |\gamma_{n,3}| &=
n^{1/2}\pth{
\int_0^{\xi_1}|h_\theta(t)|J_n(t)\diff t
+
\int_{\xi_n}^1|h_\theta(t)|J_n(t)\diff t} \\
&\lesssim  n^{1/2}\pth{
\int_0^{\xi_1}t^{\alpha-\beta}\diff t
+
\int_{\xi_n}^1\diff t}  
\lesssim n^{1/2}(\xi_1^{\alpha-\beta+1} + 1- \xi_n),
\end{align*}
which implies that 
$|\gamma_{n,3}|= O_p(n^{\beta-\alpha-1/2}+n^{-1/2}) = o_p(1).$
Finally, the desired result holds by \eqref{eq:AN_decomp}, \eqref{eq:Sn_to_S}, $\gamma_{n,i} \convp 0$, and the Slutsky's Theorem.    
\end{proof}

\subsection{Proof of Theorem~\ref{thm:gml-consistency}}

Let $\hat \theta_n$ and $Q_n(\theta)=Q_n(\theta;\bfg,W_n)$ be defined in \eqref{eq:GML-program}. 
The following lemma provides a fundamental consistency result from \cite[Theorem 2.1]{NEWEY1994}.

\begin{lemma}
\label{lem:hat_theta_cons}
Suppose that $\Theta$ is compact, and there exists a function $Q^*(\theta)$ such that $Q^*$ is continuous on $\Theta$ and uniquely minimized at $\theta^*$. If $Q_n$ converges uniformly in probability to $Q^*$, \ie, 
\[
\sup_{\theta \in \Theta} |Q_n(\theta) - Q^*(\theta)| \convp 0,
\]
then $\hat{\theta} \convp \theta^*$.
\end{lemma}

\begin{proof}[\of Theorem~\ref{thm:gml-consistency}]
    Define 
\begin{align*}
    Q^*(\theta) = ( T(\theta^*,\bfg) - T(\theta,\bfg))^\top W  (T(\theta^*,\bfg) - T(\theta,\bfg)).
\end{align*}
Clearly, $Q^*$ is continuous on $\theta$. 
Since $W$ is positive definite and $T(\theta,\bfg)$ is identifiable for $\theta\in\Theta$, $Q^*$ is uniquely minimized at $\theta^*$ in $\Theta$ with $Q^*(\theta^*)=0$. 
Abbreviate $\hat v_n = \hat v_n(\theta) = T(\theta,\bfg) -\hat T_n $ and $v = v(\theta) = T(\theta,\bfg) - T(\theta^*,\bfg) $.
Then,
\begin{align*}
    \abs{ Q_n(\theta) -  Q^*(\theta) } & \leq  \abs{(\hat v_n-v)^\top W_n (\hat v_n-v)} + 2\abs{v^\top W_n (\hat v_n-v)} + \abs{v^\top (W_n- W) v} \\ 
    & \leq \| \hat T_n - T(\theta^*,\bfg) \|_2^2 \|W_n\| + 2 \|v\|\|W_n\|\| \hat T_n - T(\theta^*,\bfg) \|_2 + \|v\|_2^2 \|W_n-W\|.
\end{align*}
{By Assumption~\ref{ass:A4}, $\sup_{\theta\in\Theta} \|v(\theta)\| <\infty$. 
 Assumption~\ref{ass:A5} yields that $\|W_n-W\|\convp 0$, and then $\|W_n\|= O_p(1)$.
Assumption~\ref{ass:A6} shows 
that $ \|\hat T_n - T(\theta^*,\bfg) \| \convp 0$.} Hence, $Q_n$ converges uniformly in probability to $Q^*$. Applying Lemma~\ref{lem:hat_theta_cons}, the desired result follows.
\end{proof}

\subsection{Proof of Theorem~\ref{thm:gml-an}}

\begin{proof}[\of Theorem~\ref{thm:gml-an}]
Denote $v_n(\cdot) = T(\cdot,\bfg) - \hat T_n$. We claim that 
\begin{align}
\label{eq:vn_an}
    n^{1/2}v_n(\theta^*) \convd N(0,\Sigma).
\end{align}

We apply the Cramér-Wold device to prove \eqref{eq:vn_an}. Let $g_a = \sum_{j=1}^m a_j g_j$ for $a=(a_1,\dots,a_m)^\top\in\reals^m$. It suffices to show that 
$n^{1/2} a^\top v_n(\theta^*) \convd N(0,a^\top\Sigma a)$ for any $a\in\reals^m$. We have $a^\top \hat T_n(\bfg) = \sum_{j=1}^m a_j \hat T_n(g_j) = \hat T_n(g_a)$ and $a^\top T(\theta^*,\bfg) =T(\theta^*,g_a)$.
Since Assumption~\ref{ass:J} is closed under linear combinations, 
\(g_a\) also satisfies Assumption~\ref{ass:J}.
Then, applying Theorem~\ref{thm:L-an} yields that
\begin{align*}
    n^{1/2} a^\top v_n(\theta^*) =  n^{1/2}(T(F_{\theta^*},g_a) - \hat T_n(g_a)) \convd
\mathcal N(0,\sigma^2(g_a)),
\end{align*}
where 
\begin{align*}
    \sigma^2(g_a) &= \iint_{(0,1]^2} (s\wedge t-st)J(s)J(t)  \diff g_a\circ F_{\theta^*}^{-1}(s)  \diff g_a\circ F_{\theta^*}^{-1}(t)\\
    &= \sum_{j,k=1}^m a_j a_k
\iint_{(0,1]^2}
(s\wedge t-st)J(s)J(t)
 \diff (g_j\circ F_{\theta^*}^{-1})(s)
\diff (g_k\circ F_{\theta^*}^{-1})(t) =  a^\top \Sigma a .
\end{align*}
Hence, \eqref{eq:vn_an} follows.

Next, denote $G(\theta) = \frac{\partial T(\theta,\bfg)}{\partial \theta} \in \reals^{m\times k}$.
The first-order optimality of $\hat \theta_n$ shows that $0 = \nabla Q_n(\hat \theta_n)
= 2 G(\hat \theta_n)^\top W_n v_n(\hat \theta_n)$.
Applying the Taylor expansion with Lagrange remainder at $\theta^*$ yields that $v_n(\hat \theta_n) = v_n(\theta^*) + \bar G (\hat \theta_n-\theta^*)$,
where $\bar G\in \reals^{m \times k}$ is defined by $\bar G_{j\ell} = {\partial T(\theta,g_j)}/{\partial \theta_\ell}\mid_{\bar \theta^{(j)} }$ for some $\bar \theta^{(j)} = \lambda_j \theta^* + (1-\lambda_j) \hat \theta_n$, $\lambda_1,\ldots, \lambda_m \in [0,1]$. 
Then, 
\begin{align*}
   G(\hat \theta_n)^\top W_n ( v_n(\theta^*) + \bar G (\hat \theta_n-\theta^*) )= 0,
\end{align*}
which implies that
\begin{align*}
    n^{1/2}(\hat \theta_n-\theta^*) = -n^{1/2} \pth{G(\hat \theta_n)^\top W_n \bar G}^{-1} G(\hat \theta_n)^\top W_n v_n(\theta^*).
\end{align*}
Since $\hat{\theta} \convp \theta^*$ holds by Theorem~\ref{thm:gml-consistency}, each $\bar \theta^{(j)}\convp \theta^*$, which by the continuity implies that $G(\hat \theta_n),\bar G \convp  G(\theta^*) = G$.
Using $W_n \convp W$, we have $(G(\hat \theta_n)^\top W_n \bar G)^{-1} G(\hat \theta_n)^\top W_n \convp (G^\top W G)^{-1}G^\top W.$
Applying Slutsky's theorem with \eqref{eq:vn_an}, \eqref{eq:gml-an} follows.

Next, suppose that $\Sigma$ is nonsingular. Let $z$ be any random vector such that $\Sigma = \Expect(zz^\top)$. Denote
$u = G^\top W z$ and $v = G^\top \Sigma^{-1} z$, such that $\Expect(u v^\top)= \Expect(v u^\top) = G^\top W G$ and  $\Expect(v v^\top) = G^\top \Sigma^{-1} G$. Define $w = u - \Expect(u v^\top) (\Expect(v v^\top))^{-1} v$, that satisfies 
\begin{align*}
    \Expect(w w^\top) & = \Expect(u u^\top) - \Expect(u v^\top) \Expect(v v^\top)^{-1} \Expect(v u^\top) \\
    &= G^\top W \Sigma WG - G^\top W G(G^\top \Sigma^{-1} G)^{-1}G^\top W G.
\end{align*}
It follows that
\begin{align*}
(G^\top WG)^{-1} \Expect(w w^\top) (G^\top WG)^{-1} &= (G^\top WG)^{-1} G^\top W \Sigma WG (G^\top WG)^{-1} - (G^\top \Sigma^{-1} G)^{-1}.
\end{align*}
The left-hand side is  positive semi-definite and is equal to zero with $W = \Sigma^{-1}$, under which the asymptotic variance in \eqref{eq:gml-an} becomes $(G^\top \Sigma^{-1} G)^{-1}$. Finally, Theorem~\ref{thm:gml-an} is proved.
\end{proof}

\vspace*{-10pt}
\appendixthree

\section{Proofs of results from Section~\ref{sec:non-asymp}}


Consider the Gaussian max-location model
\begin{equation}\label{eq:model-2-pt}
 X_i \iiddistr F_{\theta,\sigma},\qquad
 F_{\theta,\sigma}(x)=\prod_{j=1}^{k}\Phi_\sigma(x-\theta_j),
 \qquad i=1,\ldots,n,
\end{equation}
where $k\ge2$ is fixed, $\sigma>0$ is known, and
$\Phi_\sigma(x)=\Phi(x/\sigma)$. For $t>0$, write
$\Theta_{k,t}=[-t,t]^k\cap\mathbb R^k_{\uparrow}$. When $\sigma=1$,
write $F_\theta=F_{\theta,1}$ and denote its density by $f_\theta$.
Define the minimax $L_2$ risk by
\begin{equation}\label{eq:appc-minimax-risk}
 r^\star_{\sigma,t}(n,k)=\inf_{\hat\theta}\sup_{\theta\in\Theta_{k,t}}
       \Expect_{\theta,\sigma}\|\hat\theta-\theta\|_2,
\end{equation}
and write $r^\star_\sigma(n,k)=r^\star_{\sigma,1}(n,k)$.
Theorem~\ref{thm:2-rates} follows from Propositions~\ref{prop:2-ub}
and~\ref{prop:2-lb}. 

\begin{proposition}\label{prop:2-ub}
For each fixed $k\ge2$, there exist constants $A_k,C_k>0$ depending
only on $k$ such that 
\begin{equation}\label{eq:mm-upper-bound-sigma}
 r^\star_\sigma(n,k)\le C_k\left[1\wedge
    \sigma\left(n^{-1/(2k)}+e^{A_k/\sigma^2}n^{-1/2}\right)\right].
\end{equation}
\end{proposition}

\begin{proof}
Let $F_n(x)=n^{-1}\sum_{i=1}^n\mathbf 1\{X_i\le x\}$ and take
$ \hat\theta\in\operatorname*{arg\,min}_{\eta\in\Theta_{k,1}}
             \|F_n-F_{\eta,\sigma}\|_\infty.$
Fix $\theta\in\Theta_{k,1}$.
By the triangle inequality and the definition of $\hat\theta$,
$ \|F_{\hat\theta,\sigma}-F_{\theta,\sigma}\|_\infty
 \le \|F_{\hat\theta,\sigma}-F_n\|_\infty+\|F_n-F_{\theta,\sigma}\|_\infty\le 2\|F_n-F_{\theta,\sigma}\|_\infty.$
Since $F_{\eta,\sigma}(x)=F_{\eta/\sigma}(x/\sigma)$, 
by applying Lemma~\ref{lem:appc-modulus} with $t=1/\sigma$, 
we obtain 
\[
\|\hat\theta-\theta\|_2 \le\sqrt{k}\|\hat\theta-\theta\|_\infty \lesssim_k \sigma\left(\|F_n-F_{\theta,\sigma}\|_\infty^{1/k}+e^{A_k/\sigma^2}\|F_n-F_{\theta,\sigma}\|_\infty\right).
\]
Note that $\Expect \|F_n-F_{\theta,\sigma}\|_\infty \lesssim n^{-1/2}$, and applying Jensen's inequality yields $\Expect \|F_n-F_{\theta,\sigma}\|_\infty^{1/k} \lesssim_k n^{-1/(2k)}.$
Since $\|\hat\theta-\theta\|_2\le 2\sqrt{k}$ on $\Theta_{k,1}$, \eqref{eq:mm-upper-bound-sigma} follows.
\end{proof}

\begin{proposition}
\label{prop:2-lb}
Fix any $k\ge2$ and a constant $c\in(0,1/2)$.
There exists $\gamma>0$  depending only on $k,c$ such that 
    \begin{align}
r_\sigma^\star(n,k)
\ge \gamma \qth{
1\wedge \sigma 
\pth{
n^{-1/(2k)}
+  n^{-1/2}\exp(c\sigma^{-2})
}}.
         \label{eq:mm-lower-bound-sigma}
    \end{align} 
\end{proposition}

\begin{proof}
 Under the change of variables, it satisfies that $r_\sigma^\star(n,k) = \sigma r_{1,\sigma^{-1}}^\star(n,k).$
Let \(t=\sigma^{-1}\). It suffices to show that
\begin{equation}
\label{eq:mm-lower-bound-m}
r^\star_{1,t}(n,k)
\gtrsim_{k}
t\wedge 
\left( n^{-1/(2k)} + n^{-1/2}\exp(c t^2)\right).
\end{equation}

To begin with, we prove the first part of \eqref{eq:mm-lower-bound-m}. 
Set \(\epsilon=t\wedge n^{-1/(2k)} \in [0,1]\). Let $\theta_0,\theta_1$ be vectors from Lemma~\ref{lem:collision} with $\epsilon$, and abbreviate $f_{i}=f_{\theta_i}$, $i=0,1$.
Applying Le Cam's two-point method (see, \eg, \cite[Theorem 2.2]{Tsybakov2009IntroductionTN}) and Lemma~\ref{lem:collision} yields that for some $C_k>0$ depending on $k$,
\[
r^\star_{1,t}(n,k)
\ge
\frac{\|\theta_1-\theta_0\|_2}{4}
\exp(-n\chi^2(f_1\|f_0))
\gtrsim
\epsilon \exp(-C_k n\epsilon^{2k}).
\]
Since \(n\epsilon^{2k}\le1\), we have that
\begin{equation}
\label{eq:near-collision-lb}
r^\star_{1,t}(n,k)\gtrsim_k
t\wedge n^{-1/(2k)}.
\end{equation}

It remains to prove the second part of \eqref{eq:mm-lower-bound-m}:
\begin{equation}
\label{eq:hidden-lb-target}
r^\star_{1,t}(n,k)
\gtrsim
t\wedge \pth{n^{-1/2}\exp(c t^2)}.
\end{equation}
Consider \(\theta_{0,k}=(-t,t,\ldots,t), \theta_{1,k}=(-t+\epsilon,t,\ldots,t)\in \Theta_{k,t}\), with the corresponding laws $P_{0,k}$ and $P_{1,k}$, where $0\le \epsilon \le t$. 
The data processing inequality (see, \eg, \cite[Thm.~7.4]{PW-it}) yields that $\KL(P_{1,k}^{\otimes n}\| P_{0,k}^{\otimes n})\leq \KL(P_{1,2}^{\otimes n}\| P_{0,2}^{\otimes n})$. 
Therefore, it suffices to prove the results for $k=2$. 
In the sequel, we write $P_{0}=P_{0,2}$ and $P_{1}=P_{1,2}$.
Let \(\tilde Z_0,\tilde Z_1\iiddistr N(0,1)\), and \(Z_0=\frac{\tilde Z_0 - \tilde Z_1}{\sqrt{2}}, Z_1=\frac{\tilde Z_0 + \tilde Z_1}{\sqrt{2}}\iiddistr N(0,1)\). 
Define $R=t+Z_0$ and $L_\epsilon=-t+\epsilon+Z_1$.
Then $M_0=\max(R,L_0)\sim P_{0}$ and $M_1=\max(R,L_\epsilon)\sim P_1$. 
By conditioning on $\tilde Z_1$ and the convexity of the KL divergence, we get
\[
\KL(P_1\| P_0)
\le \Expect(\mu_\epsilon(\tilde Z_1) - \mu_0(\tilde Z_1))^2,
\]
where $\mu_\epsilon(\tilde Z_1)= \max(-t+\epsilon+\frac{\tilde Z_1}{\sqrt{2}},t-\frac{\tilde Z_1}{\sqrt{2}})$.
Since $|\mu_\epsilon(\tilde Z_1) - \mu_0(\tilde Z_1)|\le \epsilon \indc{-t+\epsilon+\frac{\tilde Z_1}{\sqrt{2}} \ge t-\frac{\tilde Z_1}{\sqrt{2}}}$, we obtain that
\[
\KL(P_1\| P_0)
\le \epsilon^2 \pth{1-\Phi\pth{\frac{2t-\epsilon}{\sqrt{2}}}}
\le \epsilon^2 e^{-\frac{1}{4}(2t-\epsilon)^2}.
\]
For $c<\frac{1}{2}$, take $\epsilon=\gamma\pth{t\wedge (n^{-1/2}\exp(c t^2))}$ for a sufficiently small $\gamma$ depending only on $c$ such that $\epsilon^2 e^{-\frac{1}{4}(2t-\epsilon)^2}\le \frac{1}{n}$.
Applying Le Cam's two-point method, we obtain \eqref{eq:hidden-lb-target}.

Finally, it follows from \eqref{eq:near-collision-lb}, \eqref{eq:hidden-lb-target},  and the relation $x\wedge y + x\wedge z\asymp x\wedge (y+z)$ that
\[
r^\star_{1,t}(n,k)
\gtrsim
t\wedge 
\left( n^{-1/(2k)} + n^{-1/2}\exp(c t^2)\right).
\]
This completes the proof.
\end{proof}

We now prove the inverse inequality used in Proposition~\ref{prop:2-ub}.
Let $P_\theta(z)=\prod_{j=1}^k(z-\theta_j)=z^k + a_1(\theta) z^{k-1} + \dots + a_{k-1}(\theta) z + a_{k}(\theta)$ be a monic polynomial and write $a(\theta)=[a_1(\theta),\dots,a_k(\theta)]$.
We prove the results by comparing the coefficients $a(\theta)$.

\begin{lemma}\label{lem:appc-coef}
There exist $B_k,C_k>0$ depending only on $k$ such that for every
$t>0$ and $\theta,\theta'\in[-t,t]^k$,
\begin{equation}\label{eq:appc-coef}
 \|a(\theta)-a(\theta')\|_\infty
 \le C_ke^{B_kt^2}\|F_\theta-F_{\theta'}\|_\infty .
\end{equation}
\end{lemma}
\begin{proof}
Define $q(x)=\frac{x \Phi(-x)}{\varphi(x)}=x\int_0^\infty e^{-tx-t^2/2}\,dt$, and thus $\log\Phi(-x)=-\frac{\log(2\pi)}{2}-\frac{x^2}{2}-\log(x)+\log q(x)$ for $x>0$.
Consider $x\ge 5(t\vee 1)$. Then,  
\begin{align*}
& \log F_\theta(-x) - \log F_{\theta'}(-x) = \sum_{j=1}^k \log\Phi(-x-\theta_j) - \log\Phi(-x-\theta_j') \\
=~& \frac12\sum_{j=1}^k\bigl((\theta'_j)^2-\theta_j^2\bigr) + x \sum_{j=1}^k(\theta'_j-\theta_j)
-\log\frac{\prod_{j=1}^k(1+\theta_j/x)}{\prod_{j=1}^k(1+\theta_j'/x)}
+\sum_{j=1}^k\log\frac{q(x+\theta_j)}{q(x+\theta_j')}.
\end{align*}
Since $|\theta_j|,|\theta_j'|\le t \le x/5$, both $\prod_{j=1}^k(1+\theta_j/x),\prod_{j=1}^k(1+\theta_j'/x) = 1+ O_k(\frac{t}{x})$.
By Taylor theorem, $\log u - \log v = (u-v) + (\frac{1}{v}-1)(u-v) - \frac{(u-v)^2}{2\xi^2}$ for $\xi$ between $u$ and $v$, which implies that 
\[
\log\frac{\prod_{j=1}^k(1+\theta_j/x)}{\prod_{j=1}^k(1+\theta_j'/x)}
= \Delta(x) + O_k\pth{\frac{t}{x}|\Delta(x)|}
\]
where $\Delta(x) = \prod_{j=1}^k(1+\theta_j/x)-\prod_{j=1}^k(1+\theta_j'/x)$ satisfying $|\Delta(x)|\le \sum_{j=1}^k \frac{|a_j(\theta)-a_j(\theta')|}{x^j}\triangleq E(x)$.

Next, we upper bound the contribution of $\log q$ terms.
Since $1-e^{-t^2/2}\le t^2/2$, we have $|q(z)-1|\le |z|/(\Re z)^3$ for $\Re z>0$.
Consider $\Gamma=\{z: |z|=x/2\}$ satisfying $|x+z|\le 3x/2$ and $\Re(x+z)\ge x/2$ on $z\in\Gamma$. 
Since $x\ge 5$, we have $|1-q(x+z)|\le 12/x^2 \le 1/2$, and thus $|\log q(x+z)|\le 2|1-q(x+z)|\le 24/x^2$.
Note that $\frac{P_\theta'(z)}{P_\theta(z)}=\sum_{j=1}^k\frac{1}{z-\theta_j}$.
Since $|z-\theta_j|\ge x/4$, we have $|P_\theta(z)|, |P_{\theta'}(z)| \ge (x/4)^k$. 
By comparing the coefficients of $P_\theta(z), P_{\theta}'(z)$ with $P_{\theta'}(z), P_{\theta'}'(z)$, we obtain that $|\frac{P'_\theta(z)}{P_\theta(z)}-\frac{P'_{\theta'}(z)}{P_{\theta'}(z)}| \le O_k(\frac{1}{x}E(x))$.
Then, applying Cauchy's integral formula yields
\begin{equation*}
\sum_{j=1}^k\log\frac{q(x+\theta_j)}{q(x+\theta_j')}
=\frac{1}{2\pi i}\oint_{\Gamma}\log q(x+z) \left(\frac{P'_\theta(z)}{P_\theta(z)}-\frac{P'_{\theta'}(z)}{P_{\theta'}(z)}\right)\,d z
=O_k(x^{-2} E(x)).
\end{equation*}
Combining the above analysis yields
\[
\log F_\theta(-x) - \log F_{\theta'}(-x)
= x^{-k}Q(x) + r(x),
\]
where $Q(x)$ is a polynomial of degree at most $k+1$ satisfying $|[x^{k-j}]Q(x)|= | a_j(\theta) - a_j(\theta')|$ with $[x^{j}]Q(x)$ denoting the coefficient of degree-$j$ in $Q$, and $|r(x)|=O_k((\frac{t}{x}+\frac{1}{x^2})E(x))$.

Take $x\in \{x_0,2x_0,\dots, (2k+2)x_0\}\triangleq S$ with $x_0=L_k(1\vee t)$, where $L_k$ is to be specified. 
The Lagrange interpolation polynomial of $Q$ on $S$ yields $|[x^j]Q(x)|\le O_k(x_0^{-j} \max_{x\in S}|Q(x)|)$.
Additionally, $\max_{x\in S}|r(x)|=O_k((\frac{t}{x_0}+\frac{1}{x_0^2})E(x_0))$.
Consequently, $|a_j(\theta)-a_j(\theta')|=|[x^{k-j}]Q(x)|\le C_k' x_0^j(\max_{x\in S}|\log F_\theta(-x) - \log F_{\theta'}(-x)| + (\frac{t}{x_0}+\frac{1}{x_0^2})E(x_0) )$.
By choosing $L_k$ sufficiently large such that $k C_k'(\frac{t}{x_0}+\frac{1}{x_0^2})\le 1/2$, we obtain
\[
E(x_0)
\lesssim_k \max_{x\in S}|\log F_\theta(-x) - \log F_{\theta'}(-x)|
\le \max_{x\in S}\frac{| F_\theta(-x) - F_{\theta'}(-x) |}{F_\theta(-x)\wedge F_{\theta'}(-x)}
\le e^{C_k x_0^2} \Norm{F_\theta-F_{\theta'}}_{\infty}.
\]
The conclusion follows by plugging-in $x_0 = L_k (1 \vee t)$.
\end{proof}

It remains to upper bound $\Norm{\theta-\theta'}_\infty$ in terms of $\|a(\theta)-a(\theta')\|_\infty$. 
The classical perturbation theory of roots of polynomials gives (see, e.g., \cite[Theorem VIII.2.4]{Bhatia1997})
\begin{equation}
\label{eq:roots}
\Norm{\theta-\theta'}_\infty^k 
\lesssim_k (1\vee t)^{k-1} \|a(\theta)-a(\theta')\|_\infty, 
\end{equation}
which is insufficient to derive the first term in \eqref{eq:appc-modulus}.
Below we slightly strengthen \eqref{eq:roots} by reducing the polynomial degree.

\begin{lemma}\label{lem:appc-roots}
For $\theta,\theta'\in\Theta_{k,t}$, let
$L=\max_{j}(\theta_j \vee \theta'_j) - \min_j (\theta_j \wedge \theta'_j)$.
Then
\begin{equation}\label{eq:appc-roots}
 \Norm{\theta-\theta'}_\infty^{k-1}\cdot L \lesssim_k (1\vee t)^{k-1}  \|a(\theta)-a(\theta')\|_\infty.
\end{equation}
\end{lemma}
\begin{proof}
Define monic polynomials  $f_s = s P_\theta + (1-s) P_{\theta'}$. The roots of $f_s$ trace continuous curves as $s$ goes from 0 to 1. 
There exists a curve with endpoints $a,\tilde b$ such that $|\tilde b-a|\ge \Norm{\theta-\theta'}_\infty \triangleq \Delta$.
Define $\Gamma$ to be the curve that starts from $a$ and ends at $b$, which is the first point with $|b-a|=\Delta$.
Additionally, there exists a point $z_0\in \{\theta_1,\theta_1', \dots, \theta_k, \theta_k' \}$ such that $|z_0-a|\ge L/2$. 
Let $P\in\{P_\theta,P_{\theta'}\}$ be the polynomial containing the root $z_0$, and let $p(z)=P(z)/(z-z_0)$ be a polynomial of degree $k-1$.
By \cite[Lemma VIII.1.4]{Bhatia1997}, there exists $\lambda\in \Gamma$ such that 
\[
|p(\lambda)| \ge \frac{|b-a|^{k-1}}{2^{2(k-1)-1}}.
\]
Since $f_s(\lambda)=0$ for some $s\in[0,1]$ and $|\lambda|\le |a|+ \Delta\le 3t$, we have $|P(\lambda)|\le |P_\theta(\lambda)| \vee |P_{\theta'}(\lambda)| \le |P_\theta(\lambda) - P_{\theta'}(\lambda) | \lesssim_k (1\vee t)^{k-1} \|a(\theta)-a(\theta')\|_\infty. $
Therefore, $L/2 \le |z_0-a| \le |\lambda -a| + |z_0-\lambda| \le \Delta + \frac{|P(\lambda)|}{|p(\lambda)|}\lesssim_k \frac{(1\vee t)^{k-1} \|a(\theta)-a(\theta')\|_\infty}{\Delta^{k-1}}$, where the last inequality applied \eqref{eq:roots}.
\end{proof}

\begin{lemma}\label{lem:appc-modulus}
There exist $A_k,C_k>0$, depending only on $k$, such that for every
$t>0$ and $\theta,\theta'\in\Theta_{k,t}$, 
\begin{equation}\label{eq:appc-modulus}
 \|\theta-\theta'\|_\infty\le
 C_k\left(\|F_\theta-F_{\theta'}\|_\infty^{1/k}+e^{A_kt^2}\|F_\theta-F_{\theta'}\|_\infty \right).
\end{equation}
\end{lemma}
\begin{proof}
Let $L$ be as in Lemma~\ref{lem:appc-roots} and thus $\|\theta-\theta'\|_\infty\le L$.
If $L\le 1$, by shifting all $\theta_j,\theta_j'$ to $[-1,1]$ and applying \eqref{eq:appc-coef} and \eqref{eq:roots} with $t=1$ yields \eqref{eq:appc-modulus}. 
If $L\ge 1$, Lemmas~\ref{lem:appc-coef} and~\ref{lem:appc-roots} give 
\[
\|\theta-\theta'\|_\infty^{k-1}\lesssim_k e^{B_kt^2}\|F_\theta-F_{\theta'}\|_\infty.
\]
If $\|\theta-\theta'\|_\infty \le e^{-B_kt^2}$, we get $\|\theta-\theta'\|_\infty^{k}\lesssim_k \|F_\theta-F_{\theta'}\|_\infty$;
otherwise $\|\theta-\theta'\|_\infty > e^{-B_kt^2}$, and then $\|\theta-\theta'\|_\infty\lesssim_k e^{(k-1)B_kt^2}\|F_\theta-F_{\theta'}\|_\infty.$
The conclusion follows. 
\end{proof}


\begin{lemma}
\label{lem:inv-mills-ub}
    Let $r=\phi/\Phi$, and $\tilde r(x) = (1-x)\indc{x<0} + \phi(x)\indc{x\geq 0}$.
    Then there exist universal constants $c_1, c_2 > 0$ such that for any $x$, 
    $$ c_1 \tilde r(x) \leq r(x)\leq c_2\tilde r(x).$$
\end{lemma}
\begin{proof}
For $x\geq 0$, simply we have $\phi(x) \leq r(x) \leq 2\phi(x)$. For $x\leq 0$,
the Gaussian tail bound gives that $-x \le r(x) \le -x - {1}/{x}$ for $x < -1$,
and $r(x)$ is positive on $[-1,0]$. Therefore, $r(x) \asymp 1 - x$ for $x < 0$.
Combining the two regions yields the desired result.
\end{proof}

\begin{lemma}\label{lem:collision}
Fix \(k\ge2\). There are constants \(a_k,C_k>0\) with the following property: for every \(0<\varepsilon\le1\) there exist \(\theta,\theta'\in\Theta_{k,\varepsilon}\) such that \(\|\theta-\theta'\|_2\ge a_k\varepsilon\) and \(\chi^2(f_\theta\|f_{\theta'})\le C_k\varepsilon^{2k}\).
\end{lemma}
\begin{proof}
Set $\theta_j=(2j-k-1)/(2k)$ and $p(z)=\prod_{j=1}^k(z-\theta_j)$.
Let $\theta'$ be the ordered roots
of $p+\tau$, where $\tau>0$ is a sufficiently small constant such that all $\theta' \in \Theta_{k,1}$.
Let $a_k=\|\theta-\theta'\|_2>0$.
Newton's identities therefore give $\sum_{j=1}^k\theta_j^r=\sum_{j=1}^k{\theta'_j}^r$ for $1\le r<k$.
Fixing any $x\in\reals$, denote $g(s;x,\theta)=f_{s\theta}(x)=\sum_{i=1}^k\phi(x-s\theta_i)\prod_{j\ne i}\Phi(x-s\theta_j)$ for $s\in[0,1]$. Taylor's expansion gives 
\begin{equation}
\label{eq:f_s-Taylor}
f_{s\theta}(x) = g(s;x,\theta)=\sum_{r=0}^{k-1}\frac{s^r}{r!}g^{(r)}(0;x,\theta)+ \frac1{(k-1)!}
\int_0^s
(s-u)^{k-1}g^{(k)}(u;x,\theta)\diff u.
\end{equation}
Note that $g^{(r)}(0;x,\theta)
=\left.\partial_s^r\partial_xF_{s\theta}(x)\right|_{s=0}=\partial_x\!\left[\left.\partial_s^rF_{s\theta}(x)\right|_{s=0} \right]$. Moreover, with $\ell=\log\Phi$, we have $\left.\partial_s^r\log F_{s\theta}(x)\right|_{s=0} =(-1)^r \ell^{(r)}(x)\sum_{j=1}^k \theta_j^r=(-1)^r \ell^{(r)}(x)\sum_{j=1}^k \theta_j'^r =\left.\partial_s^r\log F_{s\theta'}(x)\right|_{s=0} $ for $r\in[k-1]$.
Hence, $g^{(r)}(0;x,\theta)=g^{(r)}(0;x,\theta')$ for $r\in[k-1]$.
It follows that
\begin{align*}
|f_{s\theta}(x)-f_{s\theta'}(x)| \leq \frac1{(k-1)!} \int_0^s (s-u)^{k-1}(|g^{(k)}(u;x,\theta)|+|g^{(k)}(u;x,\theta')|)\diff u.
 \end{align*}
Denote $f_0(x)=k\phi(x)\Phi(x)^{k-1}$. By Lemma~\ref{lem:inv-mills-ub}, $\ell'(x)=r(x) \lesssim 1+|x|.$ 
Then, for any $|v|\le1$, we have 
$\left|\ell(x-v)-\ell(x)\right| \lesssim 1+|x|$. 
Also, $\left|\log{\phi(x-v)}-\log\phi(x)\right|
 \lesssim 1 +|x|$.
Then, for any $0\le s\le1$, $\abs{ \log f_{s\theta}(x) -\log f_{0}(x)} \lesssim_k 1 +|x| $.
Note that $|\phi^{(r)}(x)| = |H_r(x)\phi(x)| \lesssim_k(1+|x|)^r\phi(x)$ and $|\Phi^{(r)}(x)|\lesssim_k(1+|x|)^r\Phi(x)$
for $0\le r\le k$.
Leibniz's rule therefore yields that for any $u\in[0,1]$,
\[ 
|g^{(k)}(u;x,\theta)| = |\partial_u^k f_{u\theta}(x)|
 \lesssim_k(1+|x|)^k f_{u\theta}(x)
 \lesssim_k(1+|x|)^k \exp\pth{O_k(1+|x|)}f_0(x).
\]
The upper bound likewise holds for $|g^{(k)}(u;x,\theta')|$. 
Consequently, we obtain from \eqref{eq:f_s-Taylor} that
\[
 |f_{s\theta}(x)-f_{s\theta'}(x)|
 \lesssim_k s^k(1+|x|)^k \exp\pth{O_k(1+|x|)}f_0(x).
\]
Combining this with the lower bound $f_{s\theta'}(x) \geq \exp\pth{-O_k(1+|x|)}f_0(x)$ proves
\[
 \chi^2(f_{s\theta}\Vert f_{s\theta'})
 \lesssim_ks^{2k}\int_{\mathbb R}(1+|x|)^{2k}
                    \exp\pth{O_k(1+|x|)}f_0(x)\diff x
 \lesssim_ks^{2k},
\]
where the integral is finite since $f_0\le k\phi$.
Finally, taking $s=\varepsilon$ and the desired result holds for the pair $(\varepsilon\theta,\varepsilon\theta')$.
\end{proof}

\vspace*{-10pt}
\appendixfour

\section{Additional experimental results}

We now describe the implementation of the algorithms in Section~\ref{sec:exp}.

\emph{Maximum likelihood estimator.} 
The MLE is defined by
\[
    \hat\theta_{\mathrm{MLE}}
    \in \argmax_{\theta\in\Theta} \sum_{i=1}^n \log f_\theta (X_i),
\]
where 
\begin{align*}
 f_\theta(x)
 &=\pth{\prod_{j=1}^k F(x-\theta_j)}
   \sum_{j=1}^k\frac{f(x-\theta_j)}{F(x-\theta_j)}.
\end{align*}
Since the likelihood objective is highly nonconvex, directly applying generic optimization routines often leads to unstable numerical performance. We therefore compute the MLE using an EM-type algorithm \citep{dempster1977maximum}, in which the E-step updates the posterior winning probabilities of the competing components, and the M-step maximizes the expected complete-data log-likelihood.
Similar EM ideas have also appeared in fitting max-linear regression models \citep{Cui21Maxlinear}.  Algorithm~\ref{algo:EM} summarizes the procedure. We set maximum number of iterations as \(R_{\max}=1000\). and stop earlier if the relative change in the observed log-likelihood is at most $10^{-6}$. 

\emph{Generalized method of L-estimation.} 
As described in Section~\ref{sec:exp}, the GML estimator is implemented in three stages. First, we compute a preliminary estimator for function selection. For \(m=5\), we use the two-step GML estimate as in Algorithm~\ref{algo:2-step} based on ten fixed functions.
For \(m=7,9\),  the preliminary estimator is chosen as the  final output of \(m=5\).
Second, we apply the greedy procedure in Algorithm~\ref{algo:G-selection}  that sequentially selects test functions by minimizing the trace of the associated asymptotic covariance matrix. The class \(\mathcal H_5\) is the full 810-function Gaussian and tail-modified dictionary. \(\mathcal H_7\) and \(\mathcal H_9\) consist of truncated Gaussian density functions at 15 equally spaced and 10 target-specific locations in \([-1,2]\), respectively. 
Truncating the left tail of the test functions can yield bounded influence functions for the resulting functionals, and tuning the truncation level further  balances robustness to contamination with accuracy on clean samples.
Candidates in the latter two classes are standardized before selection. Possible singularities are handled using trace-scaled ridge regularization and Moore--Penrose inverses.
Finally, the GML estimator is obtained by applying the two-step procedure to the selected functions. 
Algorithm~\ref{algo:GML-main} summarizes the overall procedure.
To reduce computation, we precompute each test function and its derivative on a fixed grid and use numerical integration to approximate the population \(L\)-functionals.
The code and simulation records needed to reproduce the numerical experiments are available at \url{https://github.com/my126302/max_location}.

\emph{Method of moments.} The method of moments estimator minimizes the objective
\[
    \hat\theta_{\mathrm{MoM}}
    \in
    \argmin_{\theta\in\Theta}
    \left\|
        \hat m_k - m(\theta)
    \right\|_2^2,
\]
where \(\hat m_k\) and \(m(\theta)\) denote the vectors of the first \(k\) empirical and population moments, respectively. This  estimator can be sensitive to heavy-tailed observations or contamination, since high-order sample moments may be strongly affected by extreme values.


\begin{algo}[EM algorithm for max-location model (EM)]
\
\begin{tabbing}
\qquad \enspace Input data $X_1,\ldots,X_n$, dimension $k$, initial value $\theta^{(0)}\in[-1,1]^k$.\\
\qquad \enspace Input noise density $f$, distribution function $F$, maximum iteration $R_{\max}$, tolerance $\varepsilon_\ell$.\\
\qquad \enspace Sort and truncate $\theta^{(0)}$ into $[-1,1]^k$.\\
\qquad \enspace For $r=0$ to $R_{\max}-1$\\
\qquad \qquad For $i=1$ to $n$ and $j=1$ to $k$\\
\qquad \qquad \qquad Compute
$
\tau_{ij}^{(r)}
=
\dfrac{\rho(X_i-\theta_j^{(r)})}
{\sum_{a=1}^k \rho(X_i-\theta_a^{(r)})},
\quad
\rho(u)=\dfrac{f(u)}{F(u)}.
$\\
\qquad \qquad For $j=1$ to $k$\\
\qquad \qquad \qquad Set
$
\theta_j^{(r+1)}
\in
\arg\max_{a\in[-1,1]}
\sum_{i=1}^n
\left[
\tau_{ij}^{(r)}\log f(X_i-a)
+
(1-\tau_{ij}^{(r)})\log F(X_i-a)
\right].
$\\
\qquad \qquad Sort \(\theta^{(r+1)}\) increasingly.\\
\qquad \qquad Compute the observed log-likelihood $\ell(\theta^{(r+1)}) = \sum_{i=1}^n \log f_{\theta^{(r+1)}} (X_i)$.\\
\qquad \qquad If
$
|\ell(\theta^{(r+1)})-\ell(\theta^{(r)})|
\le
\varepsilon_\ell(1+|\ell(\theta^{(r+1)})|)
$
then stop.\\
\qquad \enspace Output $\hat\theta_{\rm MLE}=\theta^{(r+1)}$.
\end{tabbing}
\label{algo:EM}
\end{algo}

\begin{algo}[Two-step GML estimator (TwoStepGML)]
\
\begin{tabbing}
\qquad \enspace Input data $X_1,\ldots,X_n$, test functions $\mathbf g=(g_1,\ldots,g_m)$, parameter set $\Theta$.\\
\qquad \enspace Sort the sample as $X_{(1)}\le \cdots \le X_{(n)}$ and set $w_i=1/i$.\\
\qquad \enspace For $j=1$ to $m$\\
\qquad \qquad Compute
$
\hat T_n(g_j)=\sum_{i=1}^n w_i g_j(X_{(i)}).
$\\
\qquad \enspace Compute 
$
\hat\theta^{(1)}
\in
\arg\min_{\theta\in\Theta}
\{\hat T_n(\mathbf g)-T(\theta,\mathbf g)\}^{\top}
\{\hat T_n(\mathbf g)-T(\theta,\mathbf g)\}.
$\\
\qquad \enspace Set
$
W^{(1)}
= \Sigma^{-1}(\hat\theta^{(1)},\mathbf g).
$
\\
\qquad \enspace Compute 
$
\hat\theta^{(2)}
\in
\arg\min_{\theta\in\Theta}
\{\hat T_n(\mathbf g)-T(\theta,\mathbf g)\}^{\top}
W^{(1)}
\{\hat T_n(\mathbf g)-T(\theta,\mathbf g)\}.
$\\
\qquad \enspace Output $\hat\theta^{(2)}$.
\end{tabbing}
\label{algo:2-step}
\end{algo}

\begin{algo}[Greedy selection of test functions (GreedyGSelection)]
\
\begin{tabbing}
\qquad \enspace Input candidate pool $\mathcal H$, preliminary estimator $\tilde\theta$, target size $m$, regularization constant $\eta,\rho$.\\
\qquad \enspace Set $S_0=\varnothing$.\\
\qquad \enspace For $r=1$ to $m$\\
\qquad \qquad For each $g\in \mathcal H\setminus S_{r-1}$\\
\qquad \qquad \qquad Set $S=S_{r-1}\cup\{g\}$.\\
\qquad \qquad \qquad Compute $G(\widetilde\theta,S)$ and
        $\Sigma(\widetilde\theta,S)$.\\
\qquad \qquad \qquad Set
$\Sigma^{\mathrm{reg}}
        (\widetilde\theta,S)
        =
        (1-\rho)\Sigma(\widetilde\theta,S)
        +\rho\operatorname{diag}
        (\Sigma(\widetilde\theta,S))
        +\eta
        \frac{\operatorname{tr}
        (\Sigma(\widetilde\theta,S))}
        {|S|}I_{|S|}.$
\\
\qquad \qquad \qquad Compute
$\mathcal C(S)
        =
        \operatorname{tr}\!\left[
        \pth{
        G(\widetilde\theta,S)^\top
        \Sigma^{\mathrm{reg}}
        (\widetilde\theta,S)^+
        G(\widetilde\theta,S)}^{+}
        \right].$
\\
\qquad \qquad Choose
$
g_r\in
    \arg\min_{g\in\mathcal H\setminus S_{r-1}}
    \mathcal C
    (S_{r-1}\cup\{g\}).
$\\
\qquad \qquad Set $S_r=S_{r-1}\cup\{g_r\}$.\\
\qquad \enspace Output $\mathbf g^\ast=S_m$.
\end{tabbing}
\label{algo:G-selection}
\end{algo}

\begin{algo}[Main algorithm of GML (GML)] 
\
\begin{tabbing}
\qquad \enspace Input data $X_1,\ldots,X_n$, candidate class $\mathcal H$, number of functions $m$,\\
\qquad \enspace parameter set $\Theta$, regularization constants $\eta,\rho$,
preliminary estimator $\tilde\theta$.\\
\qquad \enspace Update test functions
$
\mathbf g^\ast
=
\text{GreedyGSelection}(\mathcal H,\tilde\theta,m,\eta,\rho).
$\\
\qquad \enspace Compute
$
\hat\theta_{\rm GML}
=
\text{TwoStepGML}(X_1,\ldots,X_n;\mathbf g^\ast,\Theta).
$\\
\qquad \enspace Output $\hat\theta_{\rm GML}$.
\end{tabbing}
\label{algo:GML-main}
\end{algo}

\paragraph{Runtime}
Figure~\ref{fig:runtime} reports the average runtime of the estimators. 
At $n=10^5$, EM algorithm takes 11.75--12.79 times as long as
GML under Gaussian noise and 43.41--51.52 times as long under the heavy-tailed Student-$t_{5.5}$ noise.
\setcounter{figure}{1}
\begin{figure}[h]
 \centering
 \includegraphics[width=\linewidth]{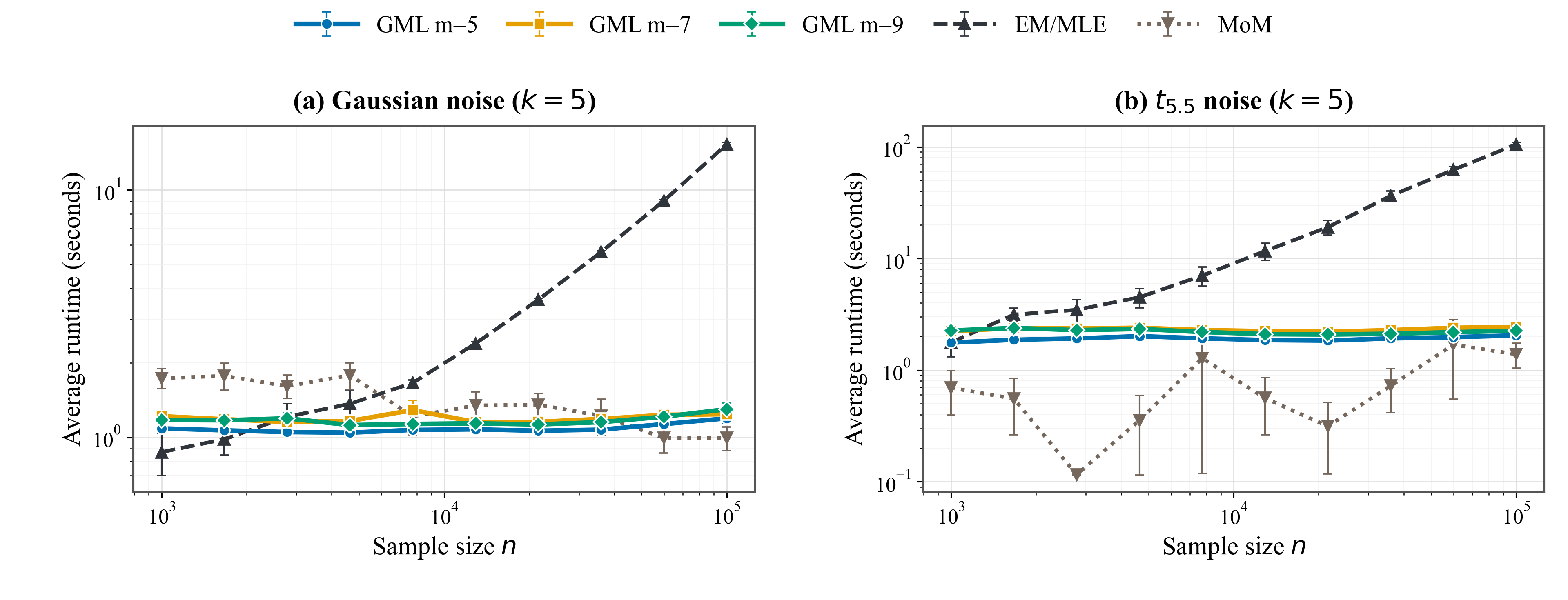}
 \caption{Average end-to-end runtime in seconds.  Error bars are Monte Carlo
 standard errors over ten serial replications.  Static grid and candidate-class
 construction is excluded.}
 \label{fig:runtime}
\end{figure}

\begin{figure}[tbp]
  \centering
  \includegraphics[width=\linewidth]{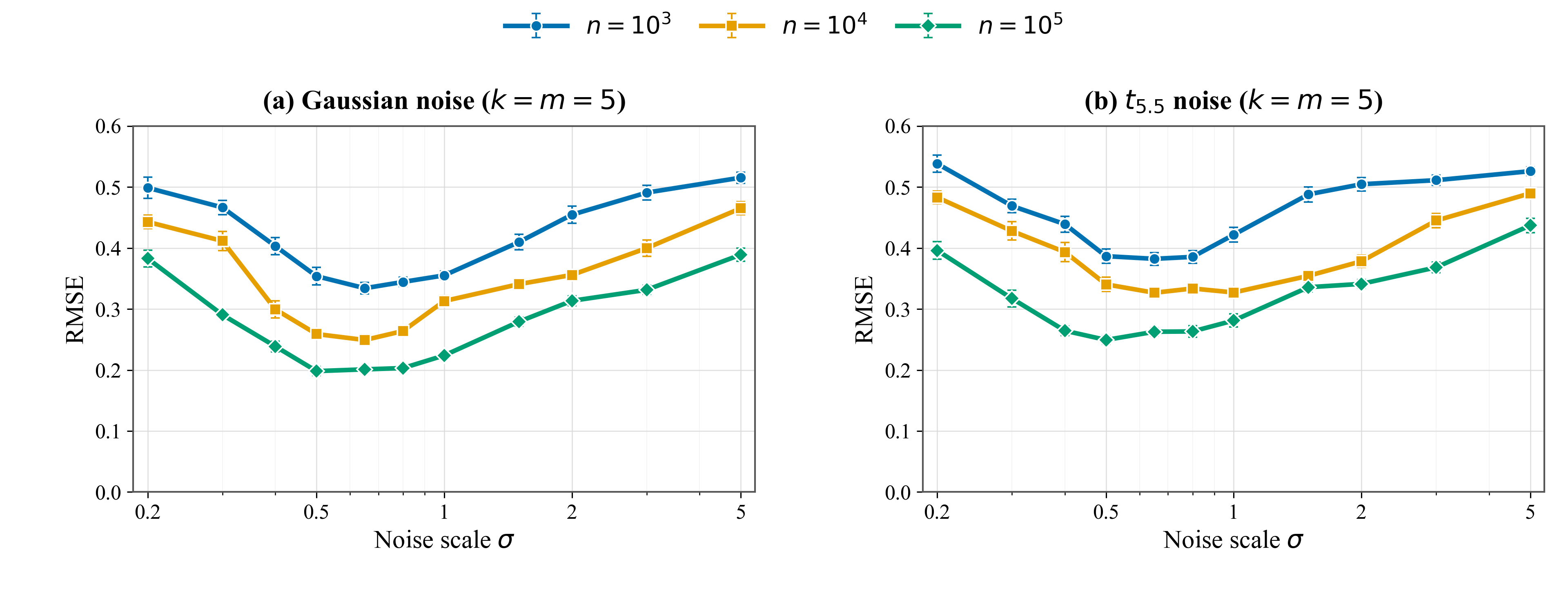}
  \caption{Effect of the noise scale on two-step GML estimation with
    $k=m=5$. Panel~(a) uses Gaussian noise and panel~(b) uses
    Student-$t_{5.5}$ noise.}
  \label{fig:gml-noise-scale}
\end{figure}

\paragraph{Effect of the noise scale}
We fix $k=m=5$ and $\theta^*=(-0.75,-0.375,0,0.375,0.75)$ and generate independent observations from $X_i=\max_{1\le j\le 5}\{\theta_j^*+\sigma Z_{ij}\}$,
where the $Z_{ij}$ are i.i.d. draws from either $N(0,1)$ or the
Student-$t_{5.5}$ distribution. At each known noise scale \(\sigma\), we apply two-step GML with five prespecified smooth step functions. Figure~\ref{fig:gml-noise-scale} illustrates this
two-sided deterioration under Gaussian noise, with the RMSE exhibiting a U-shaped pattern as $\sigma$ varies at each fixed sample size $n\in\{10^3,10^4,10^5\}$. A similar pattern appears under Student-$t_{5.5}$ noise.

